\documentclass{article}
\usepackage[utf8]{inputenc}
\usepackage{xcolor}
\usepackage{graphicx}
\usepackage{tikz}
\usepackage{hyperref}
\usepackage{csquotes}
\usepackage{amsfonts}
\usepackage[affil-it]{authblk}
\usepackage{amsmath}
\usepackage{amssymb}
\usepackage{enumitem}
\usepackage{placeins}
\usepackage{algorithm}
\usepackage{algpseudocode}
\usepackage[symbol]{footmisc} 
\usepackage{accents} 

\usepackage{amsthm}

\newtheorem*{thm*}{Theorem}

\newtheorem*{lem*}{Lemma}

\usepackage{geometry}
\usepackage{mathtools}
\usepackage{multirow}
\usepackage{siunitx}
\usepackage{natbib}

\definecolor{myred}{HTML}{F4938C}
\definecolor{mygrey}{HTML}{E8E3E3}
\definecolor{mypurp}{HTML}{DE83E0}
\definecolor{myblue}{HTML}{a1cced}

\usepackage{microtype}
\title{\textbf{Fast variational inference for Shapley values in tree-based regression}}
\author{Giorgio Spadaccini (Amsterdam UMC, Leiden University)\\
Marjolein Fokkema (TU Dortmund)\\
Mark A. van de Wiel (Amsterdam UMC)}
\affil{}
\date{}

\begin{document}
  \maketitle

\begin{abstract}
Stochastic Variational Inference (SVI) provides fast, approximate Bayesian inference on large datasets. We develop SVI for hierarchical horseshoe regression models, with tree-based predictors to allow for non-linearities and interactions.  We incorporate thresholding, so that estimation is more accurate for predictors that are more influential, and produce better estimators of the coefficients and their variance. We address the convergence challenges introduced by batching and thresholding, and also provide solutions for binary and time-to-event outcomes. Our specific motivation stems from the estimation of prediction rule ensembles, which have been shown to allow fast computation of Shapley values. Coupled with fast Bayesian estimation, this strongly enhances inference on features' effects for interpretable prediction. In simulations, we show that our proposed algorithm approximately retains the good inferential properties of Gibbs sampling for a fraction of the computational cost. We illustrate the effectiveness of our SVI approach on a large-scale ($n=21'570$) epidemiological study on predictors of cardiovascular health. Our approximation identifies several interactions which, for example, stratify the effect of age by sex and ethnicity. 
\end{abstract}

\noindent%
{\it Keywords:} Variational Bayes, Horseshoe regression, SHAP

\newpage
\setlength{\parskip}{12pt} 

\section{Introduction}
ML-driven scientific research has been gaining increasing popularity in the last decades. To combine the inferential power of statistical regression methods with the flexibility of ML, we previously proposed RuleSHAP \citep{ruleshap}, a hybrid approach that combines tree ensembling with Bayesian linear regression. Following the RuleFit method of \cite{friedman2008predictive}, RuleSHAP generates a tree ensemble and converts it to a set of dummy variables encoding node memberships. These dummy indicators are taken as features in a linear model which also incorporates the original predictors, resulting in the predictive model:
\begin{equation}
    F(x) = \hat{a}_0 + \sum_{k=1}^{p_R}{\hat{a}_k r_k(x) + \sum_{j=1}^{p_L}{\hat{b}_j x_j}}.
    \label{eq:RuleFitLinearEq}
\end{equation}
Unlike RuleFit \citep{friedman2008predictive}, RuleSHAP estimates the coefficients $\hat{a}_0,\ldots,\hat{a}_q,\hat{b}_1,\ldots,\hat{b}_p$ using a hierarchical Horseshoe regression model that separately shrinks the linear $x_1,\ldots,x_p$ and rule terms $r_1,\ldots,r_q$. This Bayesian model is defined as:
\begin{gather*}
 y|X_R,X_L,a,b,\sigma^2 \sim \mathcal{N}(X_R \cdot a+X_L \cdot b,\sigma^2I_n),\\
a_k|\lambda,\tau,\tau_R,\sigma^2 \sim \mathcal{N}(0,\lambda_k^2\tau_R^2\tau^2\sigma^2),\\
b_j|\gamma,\tau,\tau_L,\sigma^2 \sim \mathcal{N}(0,\gamma_j^2\tau_L^2\tau^2\sigma^2),\\
\lambda_k \sim \mathcal{C}^+(0,A_k),\qquad \qquad
\gamma_j \sim \mathcal{C}^+(0,1),\\
\tau,\tau_L,\tau_R \sim \mathcal{C}^+(0,1),\qquad \qquad \sigma^2 \sim \sigma^{-2}d\sigma^2,
\end{gather*}
where $X_L$ is the design matrix for the linear terms and $X_R$ is the design matrix for the rule terms. The terms $A_k$ are defined to induce stronger shrinkage for rules that are almost constant or involve many features. Importantly, in \cite{ruleshap}, we also derived an explicit formula for computing marginal Shapley values for the model in Equation~\ref{eq:RuleFitLinearEq}, providing fast computation of Shapley values and their uncertainty from the model's posterior. This enables inference on Shapley values, and we showed how it can be used for detection and inference of nonlinear and interaction effects.\par

However, the Gibbs sampling approach we developed in \cite{ruleshap} brings a high computational burden, stemming from three sources: \textbf{(i)} The number of coefficients $p=p_R+p_L$ to estimate is very large (approximately, $p_R \approx 10'000$); \textbf{(ii)} the sample size $n$ is ideally large, as this grants more discovery power; \textbf{(iii)} the number of posterior samples needed for the Gibbs sampler to converge is typically quite large, as the model has very many parameters.\par

We address these three issues by developing Stochastic Variational Inference with thresholding for fast approximation of Bayesian horseshoe regression.\par

The work is structured as follows: Section~\ref{sec:VB} introduces Variational Bayes. Section~\ref{sec:approx} discusses batching and thresholding, and how we adapt them to our setting. Section~\ref{sec:conv} addresses the challenges of estimating and ensuring convergence, while Section~\ref{sec:GLM} extends the algorithm to nonlinear outcomes. Section~\ref{sec:eval} evaluates the quality and speed of our proposed approach. In Section~\ref{sec:appl} we apply the methodology to a large epidemiological dataset on risk and protective factors for cardiovascular health. In Section~\ref{sec:concl}, we draw conclusions and discuss limitations.

\section{Variational Bayes for Horseshoe regression}
\label{sec:VB}
\subsection{Variational Bayes}
For simplicity of notation, we introduce Variational Bayes \cite{blei2017variational} for the case of non-hierarchical horseshoe regression. Variational Bayes approximates the mathematically untreatable posterior distribution $\pi(\theta|y)$ with a simpler form which ignores some of the dependencies between the model parameters. Its more extreme version, also known as ``Mean-Field approximation", enforces all parameters to be independent:
\begin{equation*}
\label{eq:VBMF}
    \pi(\beta,\lambda,\tau,\sigma|X,y) \approx q(\beta,\lambda,\tau,\sigma),
\end{equation*}
where $q(\beta,\lambda,\tau,\sigma)$ is defined as:
\begin{equation*}
    q(\beta,\lambda,\tau,\sigma)=\prod_{j=1}^pq_{\beta_j}(\beta_j)q_{\lambda_j}(\lambda_j) \cdot q_\sigma(\sigma)q_\tau(\tau).
\end{equation*}
While it produces satisfactory point estimates of the coefficient vector $\beta$, Mean-Field Variational Inference is suboptimal, as it fails to account for the correlation between the covariates and therefore the coefficients $\beta_j$. \cite{busatto2026informative} show satisfactory inference for a less extreme approximation of the posterior where the coefficients $\beta_j$ are modeled jointly:
\begin{equation*}
\label{eq:VBBusatto}
    q(\beta,\lambda,\tau,\sigma) = \prod_{j=1}^pq_{\lambda_j}(\lambda_j) \cdot q_{\beta}(\beta) q_\sigma(\sigma)q_\tau(\tau).
\end{equation*}\par

The distributions $q_\cdot(\cdot)$ in Variational Bayes approximations are chosen so as to maximize the ELBO, a quantity that is equivalent to the Kullback-Leibler divergence between the posterior $\pi(\theta|y)$ and its approximation $q(\theta)$ \citep{blei2017variational}. The components $q_\cdot(\cdot)$ are estimated using a coordinate ascent approach also known as ``CAVI". It is an EM algorithm, where in each maximization step a distribution $q_{\theta_{k}}(\theta_k)$ is estimated, conditionally on the current estimates of the other distributions:
\begin{equation*}
    q_{\theta_{k}}(\theta_k) \propto \exp\Big(\mathbb{E}\big[\log\big(\pi(\theta_k|\theta_{-k},X,y)\big)\big|\theta_k\big]\Big).
\end{equation*}
For example, at every iteration, the distribution $q_{\beta}(\beta)$ is updated as:
\begin{equation}
\label{eq:VBBeta}
\begin{gathered}
    q_{\beta}(\beta) \propto \exp\big(\frac{(\beta-\mu)^\top \Sigma^{-1}(\beta-\mu)}{2(\mathbb{E}[\sigma^{-2}])^{-1}}\big),\\
    \Sigma=(X^\top X+D)^{-1}, \qquad \mu=\Sigma X^\top y,
\end{gathered}
\end{equation}
where $D$ is a diagonal matrix whose diagonal entries are: 
\begin{equation*}
    D_{j}=\mathbb{E}[\lambda_j^{-2}]\cdot \mathbb{E}[\tau^{-2}].
\end{equation*}
Note that the distribution in Equation~\ref{eq:VBBeta} only depends on the expectations $\mathbb{E}[\lambda^{-2}],\mathbb{E}[\tau^{-2}]$ and $\mathbb{E}[\sigma^{-2}]$. After the update in Equation~\ref{eq:VBBeta}, the expectations $\mathbb{E}[\beta_j]$ and $\mathbb{E}[\beta_j^2]$ are also changed. Those affect the other distributions $q_\cdot(\cdot)$ and, in turn, the expectations of $\lambda^{-2},\tau^{-2},\sigma^{-2}$. This is repeated until convergence. In practice, it strongly resembles Gibbs sampling: while in Gibbs sampling each parameter is \textit{drawn randomly} conditionally on the other parameters, in Variational Bayes each \textit{distribution} of a parameter is \textit{estimated}, using the current estimates of the expectations of all other parameters. This is also computationally convenient as not all parameters of the distributions $q_\cdot(\cdot)$ need to be computed: for instance, the distribution $q_{\beta}(\beta)$ is only used to estimate $\mathbb{E}[\beta_j]$ and $\mathbb{E}[\beta_j^2]$, which means that rather than the whole matrix $\Sigma$, it suffices to estimate $\operatorname{diag}(\Sigma)$. \par
However, our setting requires more care, as it is extremely high-dimensional and prone to overfitting. These issues often induce underestimation of $\sigma^2$, resulting in an algorithm that diverges to a solution where $\mathbb{E}[\sigma^{-2}] \rightarrow +\infty$. Such underestimation of $\sigma^2$ is well-documented for high-dimensional settings. For Horseshoe regression, \cite{moran2019variance} argue that since the prior models $\beta$ and $\sigma^2$ jointly, estimating $\sigma^2$ conditionally on $\beta$ (i.e. $\mathbb{E}[\sigma^2|\beta,\tau,\lambda]$) is hard. For this reason, we also model $\sigma^2$ and $\beta$ jointly in our Variational Bayes approximation, i.e.:
\begin{equation}
\label{eq:OurQ}
    q(\beta,\lambda,\tau,\sigma) = \prod_{j=1}^pq_{\lambda_j}(\lambda_j) \cdot q_{\beta,\sigma^2}(\beta,\sigma^2)q_\tau(\tau).
\end{equation}
This allows for computing $\mathbb{E}[\sigma^{-2}|\tau,\lambda]$, which is \textit{marginal} over $\beta$ rather than \textit{conditional}. These quantities are easily available since, as we show in the Appendix, the marginal distributions of $\beta$ and $\sigma^2$ are Student's-$t$ and Inverse Gamma, for a factorization as in Equation~\ref{eq:OurQ}.

\section{Faster approximations}
\label{sec:approx}
\subsection{Thresholding}
Due to its typically intense computational cost, horseshoe regression and its variations have long been studied for approximations. For instance, \cite{johndrow2020scalable} 
suggest \textit{thresholding}, an approximation that disregards the effect of predictors that have a very strong shrinkage. The idea behind their algorithm is that the Gibbs sampler that draws from the conditional distribution:
\begin{equation*}
    \beta|\cdot \sim \mathcal{N}\big((X^\top X+D)^{-1}X^\top y,(X^\top X+D)^{-1}\big),
\end{equation*}
may actually be achieved by inverting the matrix $(XD^{-1}X^\top +I)$ instead. The latter matrix resembles a similarity matrix between observations, where a predictor's contribution is weighted by its shrinkage. Therefore, if a predictor is heavily shrunken, its contribution to such a similarity matrix is negligible. This approximation draws the negligible coefficients from the simpler normal distribution $\beta_j \sim \mathcal{N}(0,D_j)$ and computes $(XD^{-1}X^\top +I)$ using only the non-negligible predictors. The implementation in package \textit{Mhorseshoe} \citep{kang2025mhorseshoe} quantifies the number of non-negligible predictors as the (approximately) estimated degrees of freedom $\hat{m}$, then picks the $\hat{m}$ least shrunken predictors to estimate the similarity matrix.\par 

We adapt thresholding in our Variational Bayes implementation. We leverage the fact that Variational Bayes is a parameter estimation problem, rather than a random sampling problem. With this logic, we can choose to compare parameter estimates between iterations to make a more informed choice of which parameters should be included in the definition of $(XD^{-1}X^\top +I)$. More specifically, we can consider the coefficient vectors $\mu^{(t)}$ and $\mu^{(t+1)}$, at iterations $t$ and $t+1$ respectively. Using Equation~\ref{eq:VBBeta}, we can conclude that:
\begin{equation*}
\begin{aligned}
        \mu^{(t+1)}=\mu^{(t)}
        \iff &(X^\top X+D^{(t)})\mu^{(t+1)}=X^\top y \\
        \iff &(D^{(t)}-D^{(t+1)})\mu^{(t+1)}=\underline{0}
\end{aligned}
\end{equation*}
In particular, we can monitor for which parameters the equality $\mu^{(t+1)}=\mu^{(t)}$ is more strongly violated. If a coefficient $\mu_j$ has drastically changed in the last iteration, then we ensure the parameter is not neglected in the next iteration. Therefore, we considered $\mu_j$ non-negligible if any of the two following conditions applies:
\begin{itemize}
    \item[-] The coefficient $\mu_j$ is among the $\hat{m}$ least shrunken.
    \item[-] The coefficient $\mu_j$ is among the $\hat{m}$ coefficients with the highest value of ${\big|(D^{(t+1)}_j-D_j^{(t)}) \cdot \mu^{(t)}_j\big|}$.
\end{itemize}
In particular, if neglecting a predictor has changed its shrinkage value considerably, then the second condition ensures that the predictor is not neglected anymore.\par

We leverage the properties of VB to better estimate the neglected coefficients. More specifically, the approach developed by \cite{johndrow2020scalable} assumes that $\mathbb{E}[\beta_j]\approx 0$ and $\mathbb{V}[\beta_j]\approx D_j^{-1}$ if the shrinkage on this predictor is particularly strong. We propose to instead write:
\begin{align*}
    \mathbb{E}[\beta_{S'}]&=\mathbb{E}_{\beta_S}[\mathbb{E}_{\beta_{S'}}[\beta_{S'}|\beta_S]]\\
    &=\mathbb{E}_{\beta_S}[(X_{S'}^\top X_{S'}+D_{S'})^{-1}X_{S'}^\top (y-X_S\beta_S)]\\
    &=(X_{S'}^\top X_{S'}+D_{S'})^{-1}X_{S'}^\top (y-X_S\mathbb{E}_{\beta_S}[\beta_S]),
\end{align*}
where $S'$ denotes the set of indices of the negligible predictors and $S$ is the set of the non-negligible ones.
We then proceed by assuming that $D_{S'}>>0$ and therefore ${X_{S'}^\top X_{S'}+D_{S'}}$ is approximately diagonal, leading to the approximation:
\begin{equation*}
    \begin{aligned}
    \label{eq:threshE}
    \mathbb{E}[\beta_{S'}] &\approx \big(X_{S'}^\top (y-X_S\mathbb{E}_{\beta_S}[\beta_S])\big)\\ &\qquad\qquad\oslash \operatorname{diag}(X_{S'}^\top X_{S'}+D_{S'}),
\end{aligned}
\end{equation*}
where $\oslash$ denotes the component-wise division between vectors.\par

The estimation of the variance $\mathbb{V}[\beta_{S'}]$ may also be adjusted with similar reasoning. The Gibbs sampling scheme by \cite{johndrow2020scalable}, for instance, uses the underlying approximation:
\begin{equation*}
    D_{S'}^{-1} \approx \big((X^\top X+D)^{-1}\big)_{S'} = \mathbb{V}[\beta_{S'}]
\end{equation*}
That is, they consider $D_{S'}$ to be a good approximation of the matrix obtained when ${(X^\top X+D)}$ is inverted and the negligible row/column indices are selected \mbox{\textit{after}} matrix inversion. However, we argue that $D_{S'}$ more accurately approximates the \textit{conditional} variance, where the negligible indices $S'$ are selected \textit{before} the matrix is inverted:
\begin{equation*}
      \begin{aligned}
          D_{S'}^{-1} &\approx \big(\operatorname{Diag}(X_{S'}^\top X_{S'}+D_{S'})\big)^{-1}\\ 
          &\approx (X_{S'}^\top X_{S'}+D_{S'})^{-1} \\
          &=\mathbb{V}[\beta_{S'}|\beta_S],
      \end{aligned}
\end{equation*}
where the operator $\operatorname{Diag}()$ turns all off-diagonal entries to zero.
We therefore propose to use ${\big(\operatorname{Diag}(X_{S'}^\top X_{S'}+D_{S'})\big)^{-1}}$ as an approximation of $\mathbb{V}[\beta_{S'}|\beta_S]$ and to compute $\mathbb{V}[\beta_{S'}]$ as:
\begin{equation*}
    \mathbb{V}[\beta_{S'}]=\mathbb{E}_{\beta_S}[\mathbb{V}[\beta_{S'}|\beta_S]]+\mathbb{V}_{\beta_S}[\mathbb{E}[\beta_{S'}|\beta_S]].
\end{equation*}
In the Appendix, we show how this leads to the (recursive) approximation:
\begin{equation}
\label{eq:threshV}
    \begin{aligned}
       \operatorname{diag}&(\mathbb{V}[\beta_{S'}])\approx 2 \cdot \operatorname{diag}(X_{S'}^\top X_{S'}+D_{S'})^{-1}\\
       & - \big(\operatorname{diag}(\mathbb{V}[\beta_{S'}])\operatorname{diag}^2(X_{S'}^\top X_{S'}+D_{S'})\big)^{-1}.
    \end{aligned}
\end{equation}

\subsection{Batching and stochastic variational inference}
To further speed up computation, we rely on Stochastic Variational Inference \citep[SVI, ][]{hoffman2013stochastic}, which uses batching when updating the parameters at each iteration. More specifically, this means that we only use a subset of the observations every time we update $\mu$ and $\Sigma$ as in Equation~\ref{eq:VBBeta}. Among the many options available within ML, we choose to aggregate the estimates between iterations using Stochastic Gradient Descent with momentum \citep[SGD,][]{gitman2019understanding}. We choose SGD because our algorithm is closer to EM than it is to a plain gradient-based parameter optimization. More concretely, at every iteration, we estimate the optimal value of each parameter. This contains more information than just a gradient, since a gradient only represents the general direction of where the optimal parameter is. For our algorithm, on the other hand, we also know the exact step size needed to reach the optimal value. This renders approaches such as Adam, where the step size is rescaled, superfluous.\par

\section{Convergence}
\label{sec:conv}
As SVI is an SGD-based iterative algorithm, it is important to ensure good convergence. Traditional Variational Bayes approaches assess convergence by tracking the ELBO, which we also do with our method. However, as with most SGD-based ML algorithms, running the training process for too many iterations/epochs leads to overfitting and should thus be avoided. In our setting, this phenomenon happens as well. More specifically, the global shrinkage parameter $\tau$ is updated according to the variance of the coefficients, as estimated by $\operatorname{diag}(\Sigma)$. Our intuition behind this is that if a coefficient has large variance, then it is potentially very informative and therefore should not be shrunken excessively. Since $\operatorname{diag}(\Sigma)$ is estimated from batches, its computation is fairly unstable. Such instability, combined with the fairly large number of predictors, means that at any iteration there are always at least a few coefficients which appear to have extremely high variance, simply due to chance fluctuations. These coefficients induce the global shrinkage $\tau$ to be weaker. As a result, the global shrinkage will slowly, but constantly weaken if the algorithm is left to run indefinitely. This goes against the logic of a traditional Variational Bayes approach, where the longer one runs the algorithm, the more accurate convergence is.\par

To avoid running the algorithm for too long, we propose the use of CPO, which is often proposed as a Bayesian equivalent to Leave-One-Out Cross-Validation that does not require refitting the model multiple times \citep{bozorgzadeh2019bayesian}. For the case of Variational Bayes, where the posterior distribution is simplified, we can obtain a direct estimate of CPO (see Section~\ref{subsec:CPO} of the Appendix):
\begin{equation}
\widehat{\text{CPO}}=\prod_{i=1}^n\frac{\big(\mathbb{E}[\sigma^{-2}] + \frac{n \cdot (y_i-\hat{y}_i)^2}{(1-v_i)}\big)^{(n-1)/2}}{\mathbb{E}[\sigma^{-2}]^{n/2}},
\end{equation}
where $\hat{y}_i$ is the estimated prediction and ${v_i=\mathbb{V}[\hat{y}_i]\cdot \mathbb{E}[\sigma^{-2}]}$.
This metric may be used as a sanity check to ensure the algorithm has not started deteriorating.\par

We also wish to note that this weakening of the global shrinkage is much less present if thresholding is used. This is a consequence of the fact that thresholding only uses batching for the (typically few) entries of $\operatorname{diag}(\Sigma)$ which are considered non-negligible, whereas the negligible entries are estimated from the simpler expression in Equation~\ref{eq:threshV}. This expression only relies on the pre-computed $\operatorname{diag}(X^\top X)$, which uses all observations in the dataset and is thus insensitive to batching.\par

We rely on the stronger stability of the thresholding algorithm and use the following procedure:
\begin{enumerate}
    \item Fit the Stochastic Variational Inference algorithm \textit{with} thresholding, until convergence.
    \item Refine the approximate fit with a low number of iterations from the SVI algorithm \textit{without} thresholding, where the distribution of the global shrinkage parameter $\tau$ is not updated, but is instead fixed to the distribution estimated in the first step.
\end{enumerate}

\section{Nonlinear outcomes}
\label{sec:GLM}
Beyond the setting of linear regression, horseshoe regression is also available for binary outcomes \citep{polson2013bayesian} and time-to-event outcomes \citep{maity2019integration,bonato2011bayesian}. For the case of logistic regression as described by \cite{polson2013bayesian}, we view the posterior $\pi(\theta|X,y)$ as the marginalization of a broader distribution where the parameters $\omega_1\ldots,\omega_n$ have been integrated out:
\begin{equation*}
    \begin{aligned}
        \pi(\theta|X,y)&=\int_{[0,+\infty)^n}\pi(\theta,\omega|X,y)d\omega_1\cdots d\omega_n,
    \end{aligned}
\end{equation*}
where the parameters $\omega_1,\ldots,\omega_n$ follow a Polya-Gamma prior distribution. The intuition behind the parameter $\omega_i$ is that it represents the scale to which the centered outcome $y=\pm0.5$ should be ``stretched" so that it may be viewed as log-odds and be predicted directly on the linear scale.\par 

We thus perform logistic regression using SVI to approximate the broader distribution $\pi(\theta,\omega|X,y)$. We factorize the parameters $\omega_i$ separately from everything else:
\begin{equation*}
q=q_\beta(\beta)q_{\omega}(\omega)q_\tau(\tau)\prod_{j=1}^pq_{\lambda_j}(\lambda_j).
\end{equation*}
Note that $q_{\sigma^2,\beta}$ is now replaced by $q_\beta$, as $\sigma^2$ is not included in the definition of the posterior distribution for logistic regression. On the other hand, the parameters $\omega_i$ which replace $\sigma^2$ are not present in the prior distribution of $\beta$. This means that we do not incur the problem described by \cite{moran2019variance} for linear regression, and therefore $\beta$ and $\omega_i$ may be modeled separately as their conditional expectations do not diverge.\par

Introducing these ``log-odds-scale" parameters $\omega_i$ makes convergence much slower, since at every iteration the value of $\omega_i$ is estimated conditionally on the value of $\beta$. This means that if $\beta$ is small, then $\omega_i$ will induce only a small change in the magnitude of the log-odds, which in turn will not make $\beta$ significantly larger in the short term. While in the long run $\beta$ would become larger and so would the log-odds scale, this process is too slow for practical settings. To force the algorithm to explore larger values of $\omega_i$ more quickly, we propose to periodically update the scale of $\omega$ as follows:
\begin{itemize}
    \item[-] Estimate the log-odds $\hat{\eta}$ using the current estimate of $\beta$.
    \item[-] Fit a univariate logistic regression with $y$ as the outcome and $\hat{\eta}$ as the predictor. This produces the approximation $y \approx \frac{\exp(c \hat{\eta})}{1+\exp(c \hat{\eta})}$ for a constant $c$.
    \item[-] Multiply the current estimate of $\mathbb{E}[\omega_i]$ by $c$.
\end{itemize}
This procedure is executed only every e.g. 100 iterations, so that the algorithm will explore larger values of $\omega_i$, but can shrink back to smaller values of $\omega_i$ if the posterior suggests so. \par

For time-to-event modeling with right censoring, we implement an Accelerated Failure Time (AFT) model where the time-to-event follows a log-normal distribution, as in the \textit{horseshoenlm} package \citep{maity2019integration}. Similarly to the case of logistic regression, we view the posterior distribution $\pi(\theta|X,y)$ as a marginalization of a broader distribution that also includes auxiliary variables. The auxiliary variables are the true times-to-event $t^{(cen)}$ that were not observed due to censoring:
\begin{equation*}
    \pi(\theta|X,y)=\int_{[0,+\infty)^{n_{cen}}}\pi(\theta,t^{(cen)}|X,y)dt^{(cen)},
\end{equation*}
where the censored times $t^{(cen)}$ follow a log-normal prior distribution. We once again use SVI to estimate the broader distribution, where the unobserved outcomes are also parameters of the model. Concretely, this means that we impute the values $\mathbb{E}[t^{(cen)}]$ and then account for the uncertainty of the imputation when estimating $\sigma^2$.\par 

Details for the implementation of both logistic regression and AFT modeling are provided in Sections~\ref{subsec:AFT} and~\ref{subsec:logistic} of the Appendix.

\section{Model evaluation}
\label{sec:eval}
\subsection{Methods}
We evaluate the accuracy of the approximation techniques discussed above to fit the RuleSHAP model as in Equation~\ref{eq:RuleFitLinearEq}. More specifically, we compare:
\begin{itemize}
    \item[-] \textbf{GS}: Gibbs sampling as implemented in \cite{ruleshap}.
    \item[-] \textbf{MS}: Gibbs sampling with thresholding. We extended the sampling procedure of \cite{johndrow2020scalable,kang2025mhorseshoe} to hierarchical models with structured shrinkage, and determined the starting point of the Markov Chain by using ridge regression on the rule terms and horseshoe regression on the linear terms.
    \item[-] \textbf{SVI}: our proposed Stochastic Variational Inference approximation.
    \item[-] \textbf{BART}: a Bayesian Additive Regression Tree ensemble model as implemented from the R package \textit{dbarts}. This is used as a reference for other Bayesian tree-based ML models.
\end{itemize}
The four models are fitted on simulated data with sample sizes ${n=1'000,3'000,5'000,10'000}$, with 20 replicates per sample size. GS is excluded from the comparison for $n = 10'000$, as it requires too high computational costs. The data were generated as in \cite{ruleshap}, akin to the Friedman data-generating function:
\begin{equation*}
    \begin{aligned}
    \label{eq:FriedmanGenFunct}
    &x_1,\ldots,x_{5} \sim \mathcal{U}(0,1),\\
    &\epsilon \sim \mathcal{N}(0,\sigma^2),\\
    &y=10\sin(\pi x_1x_2)+20(x_3-0.5)^2+10x_4+5x_5+\epsilon,
\end{aligned}
\end{equation*}
where the predictors $x_1\ldots,x_{10}$ have correlation $\rho=0.3$ and $\sigma^2=100$ accounts for approximately $80\%$ of the total variance of the outcome. The latter two adaptations to the original Friedman data-generating function were chosen so as to make it more representative of real-world health applications. The four models are compared in terms of predictive performance, computation time and quality of the estimated local feature effects.\par

To ensure both convergence and a good resolution of the credible intervals, the Gibbs-sampling-based approaches are set to draw 10'000 posterior samples. The Variational Bayes approximation was run for 7'000 iterations in total, out of which 5'000 used thresholding. We visually inspected stabilization of the CPO for the first five replicates (Figures~\ref{}~-~\ref{} in the Appendix), confirming that these numbers suffice for all values of $n$.

\subsection{Results}
Table~\ref{tab:CompTimes} shows the mean computation time for all algorithms. As expected, SVI produces the fastest approximation of ruleSHAP, and its relative computational gains increase with sample size. MS' use of thresholding also significantly benefits computation time, while the computational cost of GS becomes prohibitive for large values of $n$. BART models are by far the quickest to fit.\par 

\begin{figure}[h]
    \centering
    \includegraphics[width=\linewidth]{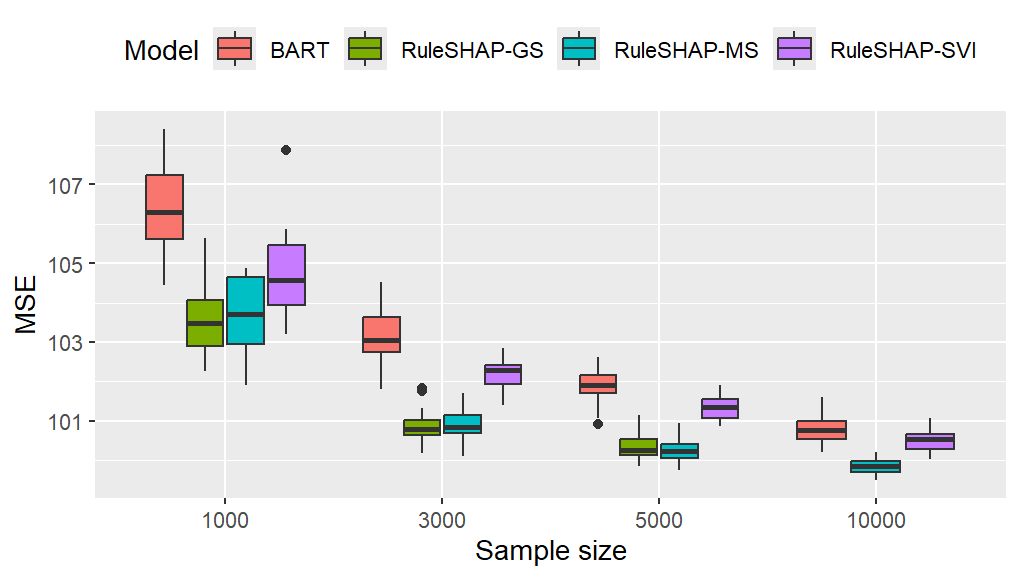}
    \caption{Estimated Mean Squared Errors from RuleSHAP models and BART models.}
    \label{fig:MSEs}
\end{figure}

Mean squared errors (MSEs) of each model are presented in Figure~\ref{fig:MSEs}. While MS has predictive performance similar to GS, SVI seems to slightly lag behind in prediction. This discrepancy diminishes as sample size increases. This is to be expected: for large $n$, the likelihood dominates the posterior distribution more and more, thus enforcing the posterior distribution of $\beta$ to get progressively closer to normal. BART achieves the worst MSE across all sample sizes.\par

\begin{figure*}[h]
    \centering
    \includegraphics[width=.8\linewidth]{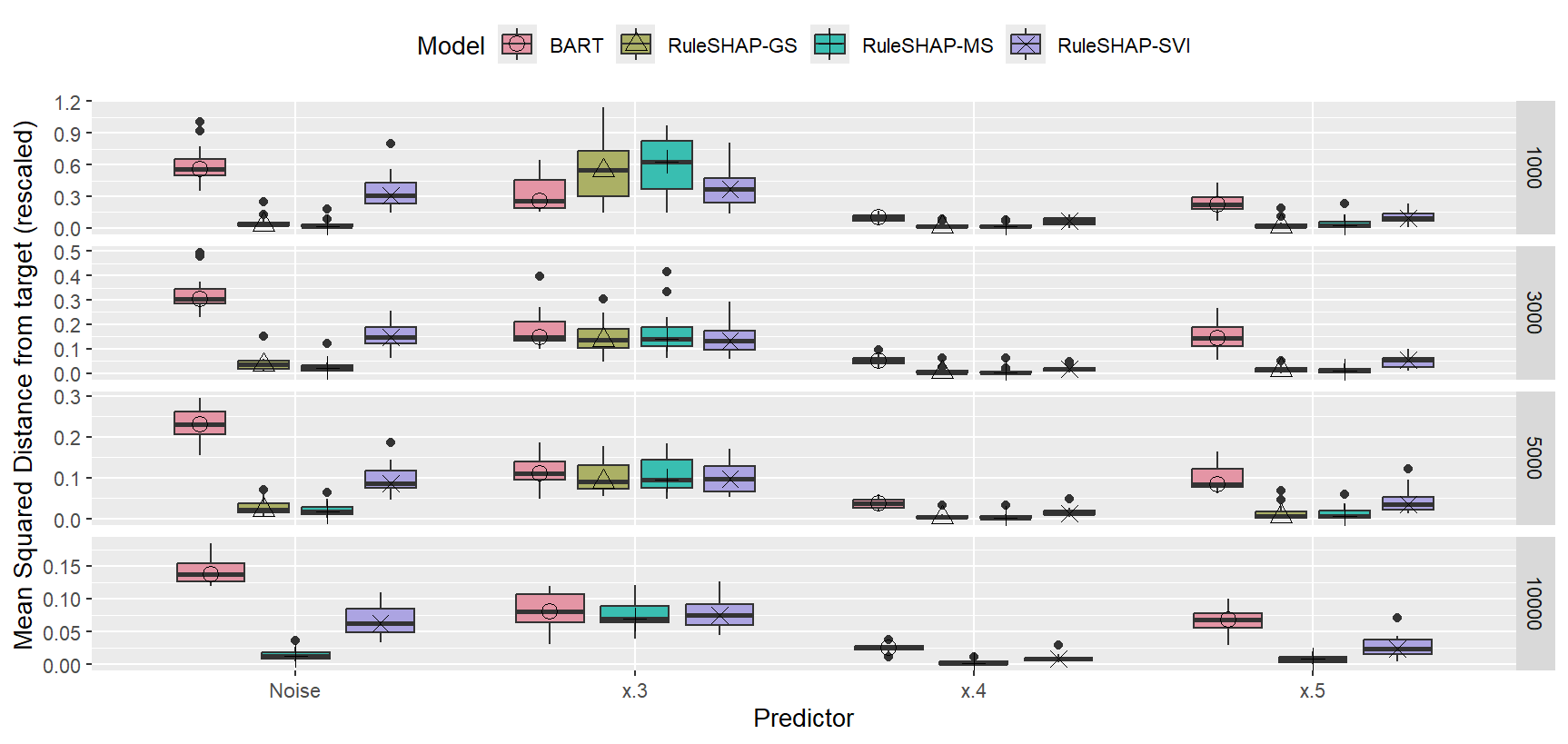}
    \caption{Squared distance between true feature effects and local effects estimated with SHAP. Note: the scale of each effect is different.}
    \label{fig:locimpdists}
\end{figure*}

Next, we assess how accurately each algorithm reconstructs features' effects. Figure~\ref{fig:locimpdists} shows the mean squared distance between the estimated and the true features' effects. Following the experiment we ran in \cite{ruleshap}, we re-scaled such squared distances to be proportions. The $y$-axis may thus be interpreted as a ``proportion of unexplained variance" for the effect of each individual feature. This suggests that the computational speed of SVI comes at a very slight or no cost to feature effect reconstruction. \par

\begin{figure*}[h]
    \centering
    \includegraphics[scale=.5]{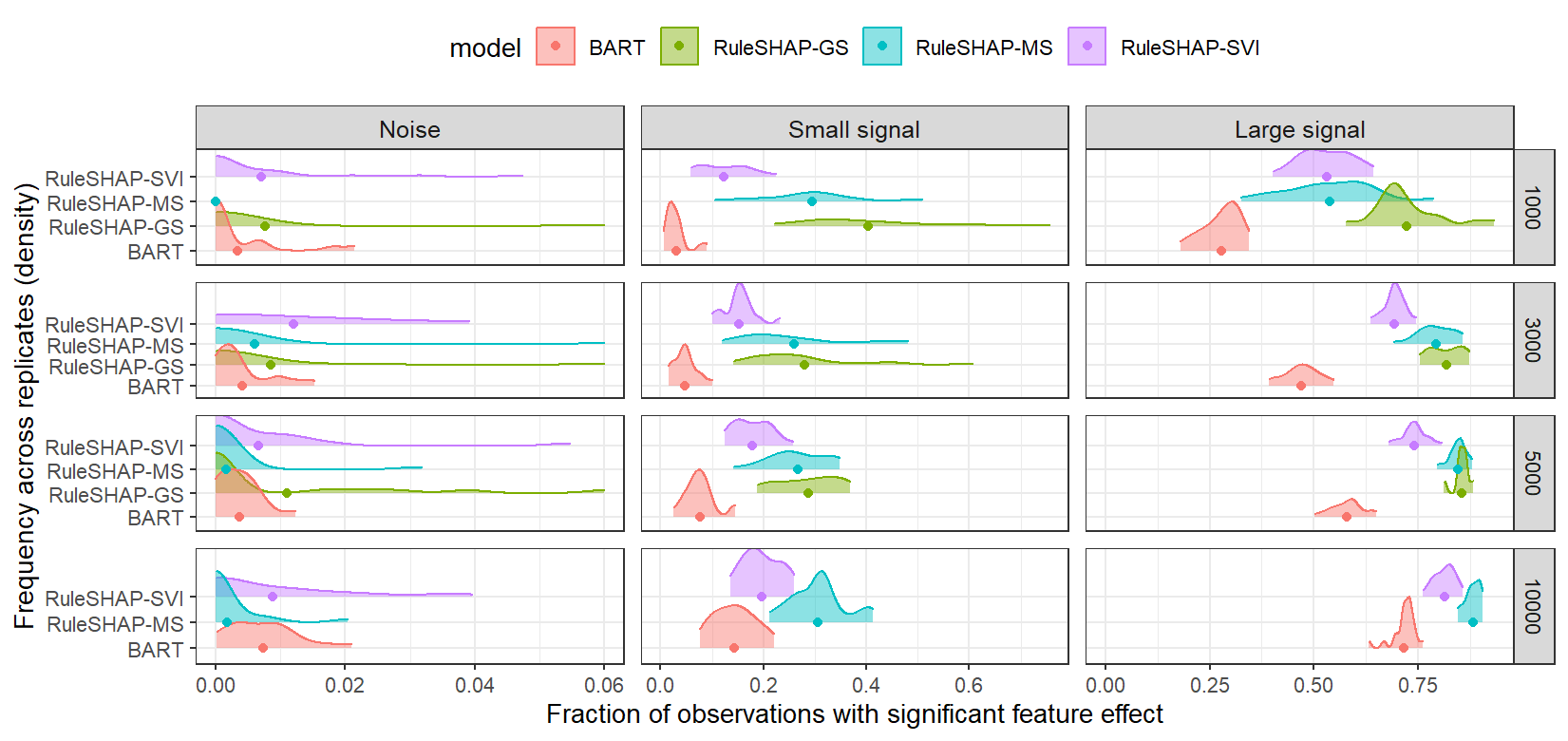}
    \caption{Estimated rejection rates at the local level, using Shapley values on RuleSHAP models and BART models.}
    \label{fig:rejrates}
\end{figure*}

Finally, we assess if SVI produces plausible uncertainty quantification for SHAP values. For this purpose, we use the credible intervals of the SHAP values to establish whether the effect of a feature for an observation is significant. Figure~\ref{fig:rejrates} shows the density plot for how often the effect of a feature was significant. Results are separately presented for true effects that are null, weak or strong. Overall, BART appears most conservative, while GS appears least conservative. MS matches GS for signal effects at $n>1'000$, and is even more conservative against null effects. SVI, on the other hand, tends to produce wider intervals and thereby reduces the significance rates across all types of signal. Similar as for predictive performance, the gap between SVI and the Gibbs samplers narrows with larger sample sizes. \par

It is interesting to note that, for $n=1'000$, MS has poorer signal reconstruction and lower discovery power of large signal, compared to GS. This is likely due to the fact that the degrees of freedom in MS are $\leq n$. When sample size is too small, thresholding neglects most coefficients, thus enforcing too much sparsity and inaccurate feature effect reconstruction. This is not a problem for SVI, as the algorithm more accurately estimates neglected coefficients by shrinking them less.

\begin{table*}[h]
    \centering
    \begin{tabular}{c|S[table-format = 1.3]S[table-format = 2.3]S[table-format = 2.3]S[table-format = 1.3]}
    \multirow{2}{*}{Model} & \multicolumn{4}{c}{Computation time} \\
     & {$n=1'000$} & {$n=3'000$} & {$n=5'000$}& {$n=10'000$} \\\hline
 RuleSHAP-GS & 2.494 & 20.488 & 57.497& {-} \\
 RuleSHAP-MS & 0.340 & 1.036 & 1.716 & 4.025\\
 RuleSHAP-SVI & 0.173 & 0.258 & 0.344 & 0.528\\
 BART & 0.001 & 0.002 & 0.003 & 0.005
    \end{tabular}
    \caption{Mean computation times for BART and RuleSHAP models, in hours. Computation time is averaged across different sample sizes and different type of (approximate) horseshoe regression.}
    \label{tab:CompTimes}
\end{table*}

\section{Risk and protective factors for cardiovascular health}
\label{sec:appl}
We apply our SVI approximation of RuleSHAP regression to data from the HELIUS epidemiological cohort study \citep{snijder2017cohort}. Specifically, we predict systolic blood pressure and cholesterol level as a function of age, sex, ethnicity, BMI, glucose level and coffee and cigarette consumption. As a form of negative control, we added four standard normally distributed noise features to the datasets. Of the $21'570$ total observations in the HELIUS study, we used $n=20'000$ to train the model, and retained 1'570 observations for testing. The model fitting procedure took approximately 1.5 hours on a high performance cluster (dual Xeon 6126@2.60GHz, 50GB of memory allocated). Extrapolating from Table~\ref{tab:CompTimes}, we estimate that GS would take more than 400 hours of computation, while MS would require at least 8 hours. To allow for a more direct comparison with the results in \cite{ruleshap}, we also fitted our proposed approach on $n=10'000$ observations.\par

For both sample sizes, the SHAP values produced by the RuleSHAP-SVI model are plotted in Figures~\ref{fig:sbpSHAP}~and~\ref{fig:sbpSHAPN1e4} for the outcome of systolic blood pressure and Figure~\ref{fig:cholSHAP}~and~\ref{fig:cholSHAPN1e4} for the outcome of cholesterol, in the Appendix. Point estimates are enhanced with credible intervals, which are color-coded to denote significance. Credible intervals exclude zero for only a very slight fraction of the observations for the noise features. Compared to the features' effects we estimated in \cite{ruleshap}, the overall shape of the effects of the features is preserved. However, the effect of noise features is shrunken less, while signal effects look smoother, indicating that fewer interactions are captured. Compared to the results in our previous work, a significant effect seems to be observed less often. The heatmaps in Figures~\ref{fig:cholInter} and \ref{fig:sbpInter} count for how many observations interaction SHAP values \citep{lundberg2018consistent} were observed to be significant, out of a sample of 1'000 randomly drawn observations. The strongest interactions found in \cite{ruleshap} (between sex and age and between ethnicity and age) are also significant for many observations when using SVI. However, when sample size is increased to $n=20'000$, one more interaction effect between BMI and sex is discovered when predicting cholesterol levels.

\section{Discussion}
\label{sec:concl}

We implemented Stochastic Variational Inference (SVI) to produce fast approximation of hierarchical horseshoe regression and used it to for inference on SHAP values from prediction rule ensembles. More specifically, we adapted thresholding and batching to Variational Bayes and developed better estimators of the coefficients and their variances. We developed extensions  to binary and time-to-event outcomes, and produced estimations for convergence metrics such as ELBO and CPO.\par 

Our results from simulations and the HELIUS data suggest that our proposed approach yielded a strong gain in computation time, especially compared to Gibbs sampling. As sample size increases, this gain in time efficiency increases, since computation time increases at lower rates for SVI than for other horseshoe regression methods. \par 

Thresholding-based Gibbs Sampling (as adapted from the \textit{Mhorseshoe} package) also seems to yield a very strong gain in computational time, and for $n>1'000$ it very closely matched the results of the plain Gibbs Samplers, in our simulation. This gain in computing time depends strongly on the underlying sparsity level, which is less the case for our approach. This approximation also had a very strong ability to distinguish signal from noise, up to par with Gibbs Sampling. For the lower sample size $n=1'000$, the thresholding approximation is too restrictive, as it only updates at most $n$ coefficients. For such settings, one could consider plain Gibbs Sampling.\par

For larger sample sizes, the posterior resembles a normal distribution and SVI progressively matches the performance of the Gibbs Sampling approaches, while remaining the fastest. Looking at uncertainty quantification, we notice that our proposed approach estimates wider credible intervals, which explains its lower significance rates.\par

Overall, our approach sacrifices some discovery power for considerable gains in computational costs. For medium sample sizes, an \textit{Mhorseshoe}-based approach seems most beneficial, given its high-quality approximation and reasonable computational times. For very large sample sizes, where SVI's normal approximation is more competitive and computational gains are sizable, our proposed approach seems most beneficial.\par

Future works could focus on how batching affects the parameter estimates: from our experience, smaller batch sizes induce stronger shrinkage towards smoother, interaction-less features' effects. We believe this to be due to the fact that the smaller the batch, the more often rare rules (such as interaction terms) will appear constant on the batch at hand, and will thus be shrunken to have a null coefficient. Furthermore, the work by \cite{polson2013bayesian} could be leveraged further to implement an SVI algorithm for count outcomes. In AFT regression, one could explore the benefits or re-formulating the posterior using Craig's formula for the Q-function \citep{craig1991new}. Alternatively, AFT regression could be implemented to include left censoring. Lastly, as we already pointed out in our previous work, RuleSHAP-based approaches produce uncertainty quantification for features' effects at the level of each observation in the data. Researchers, on the other hand, are typically interested in inference on the overall significance of a feature. Future research should therefore build global inference for the effect of a feature on the outcome.

\section{Code}
The code used to run the analysis was adapted from the code of our previous analysis in \cite{ruleshap} and the R package \textit{Mhorseshoe} \cite{kang2025mhorseshoe}. As our function was implemented in C++, the functions \textit{expint\_E1} from package \textit{expint} and \textit{pnorm} from package \textit{stats} were converted to C++. The code is available on GitHub at the link \href{https://github.com/GiorgioSpadaccini/RuleSHAP-SVI}{https://github.com/GiorgioSpadaccini/RuleSHAP-SVI}.

\bibliographystyle{agsm}
\bibliography{reference}
\addcontentsline{toc}{chapter}{References}

\newpage

\onecolumn
\newpage

\renewcommand{\thefigure}{S\arabic{figure}}
\setcounter{figure}{0}
\renewcommand{\thetable}{S\arabic{table}}
\setcounter{table}{0}

\section{Supplementary Material}

\FloatBarrier

\begin{figure*}[h]
    \centering
    \includegraphics[width=\linewidth]{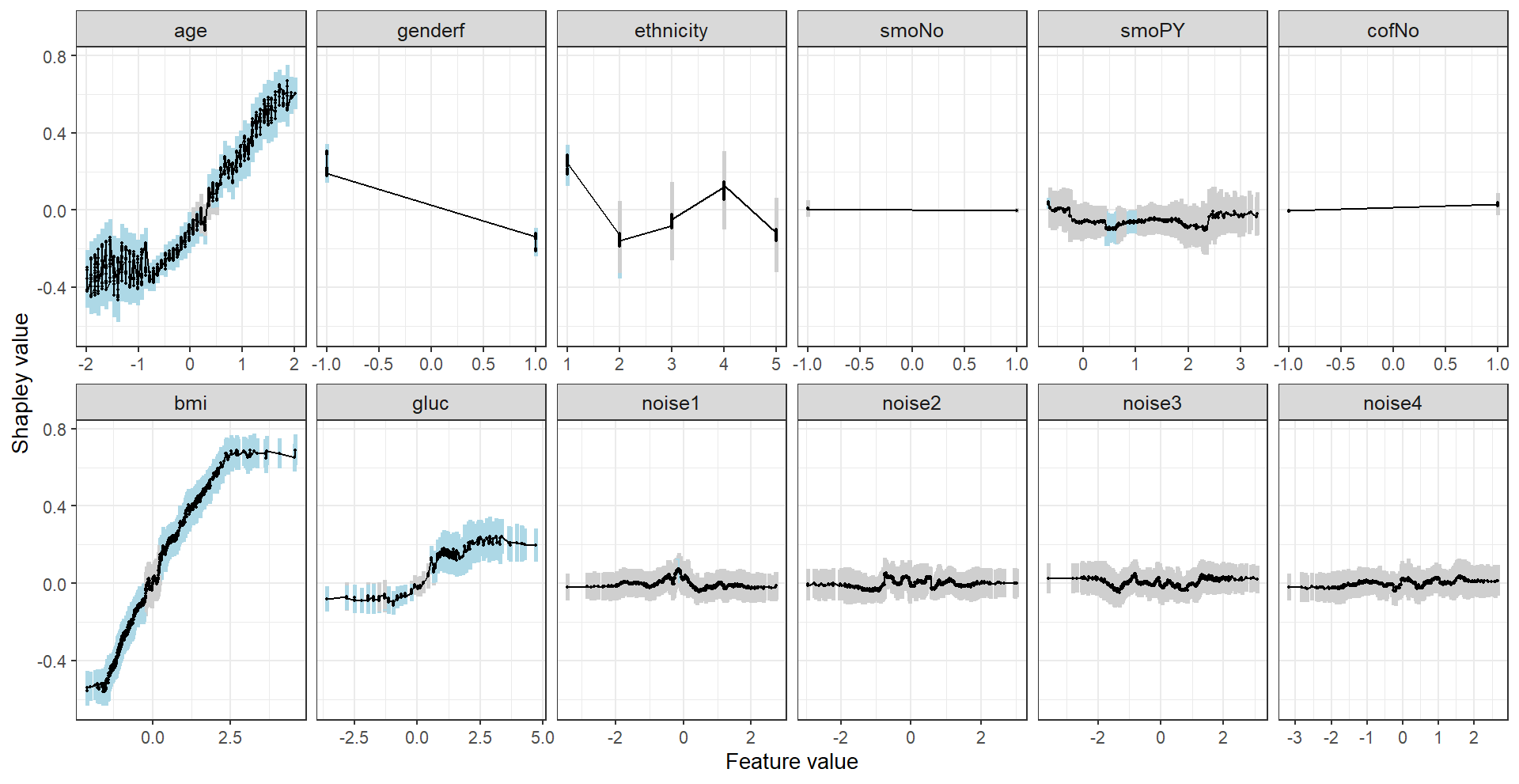}
    \caption{SHAP values for a RuleSHAP model fitted on the HELIUS data to predict systolic blood pressure from $n=20'000$ trianing observations. SHAP values are computed for a sample of 1'000 observations.}
    \label{fig:sbpSHAP}
\end{figure*}

\begin{figure*}[h]
    \centering
    \includegraphics[width=\linewidth]{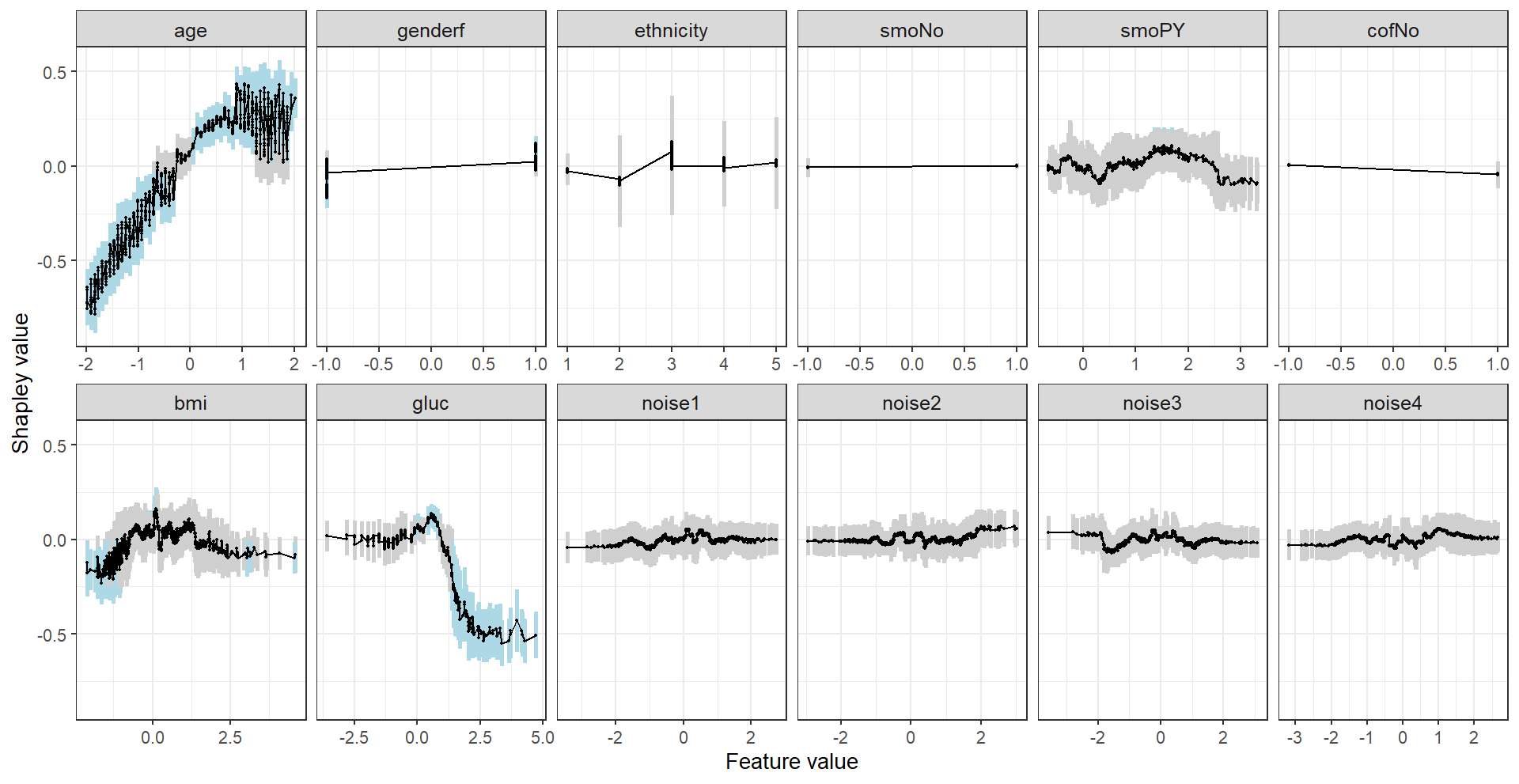}
    \caption{SHAP values for a RuleSHAP model fitted on the HELIUS data to predict cholesterol from $n=20'000$ trianing observations. SHAP values are computed for a sample of 1'000 observations.}
    \label{fig:cholSHAP}
\end{figure*}

\begin{figure}
    \centering
    \includegraphics[width=\linewidth]{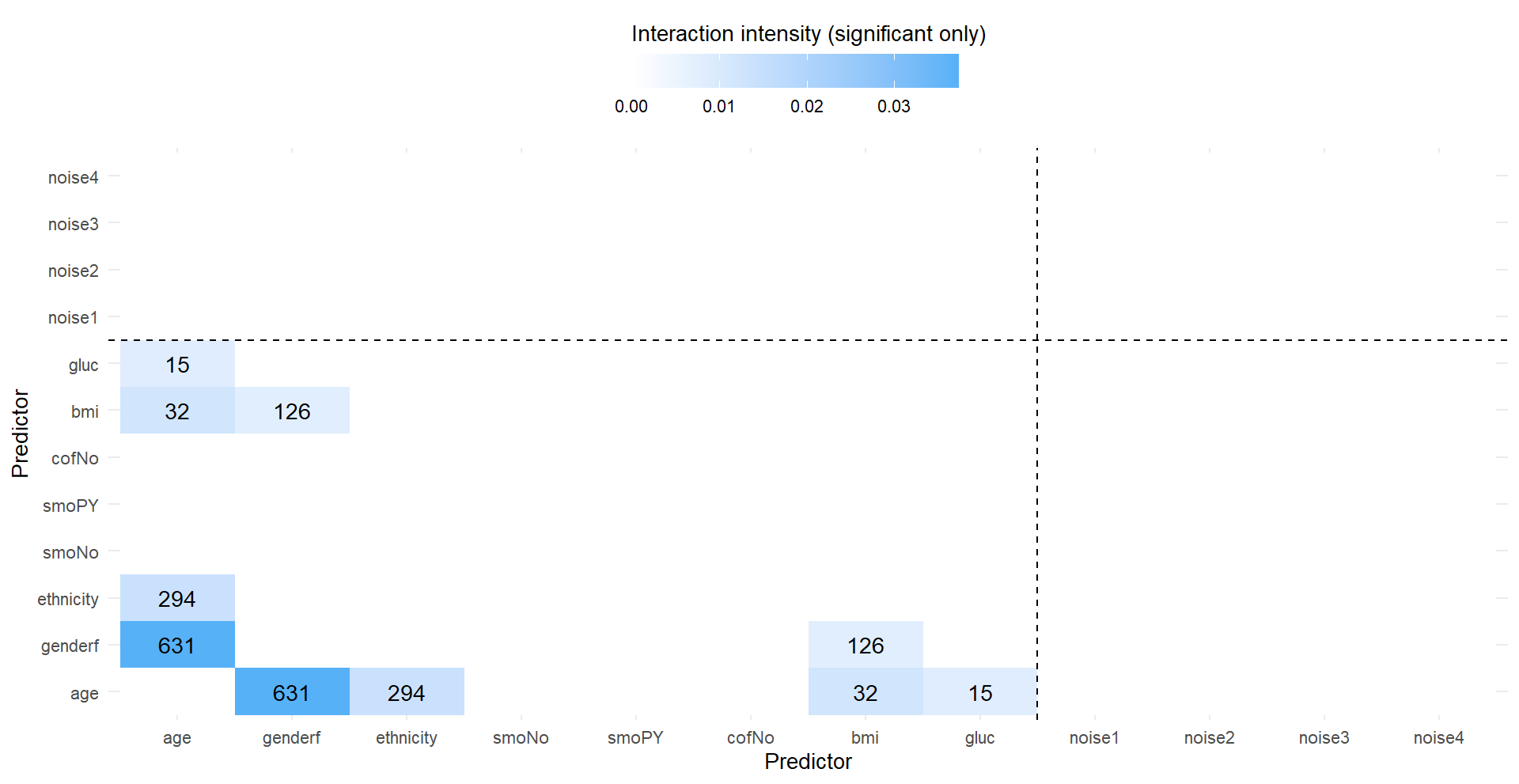}
    \caption{Heatmap of interactions for a RuleSHAP model estimated with Variational Bayes to predict cholesterol from $n=20'000$ training observations. Numbers in the tiles represent how many observations, out of the sample of 1'000, show a significant interaction effect.}
    \label{fig:cholInter}
\end{figure}

\begin{figure}
    \centering
    \includegraphics[width=\linewidth]{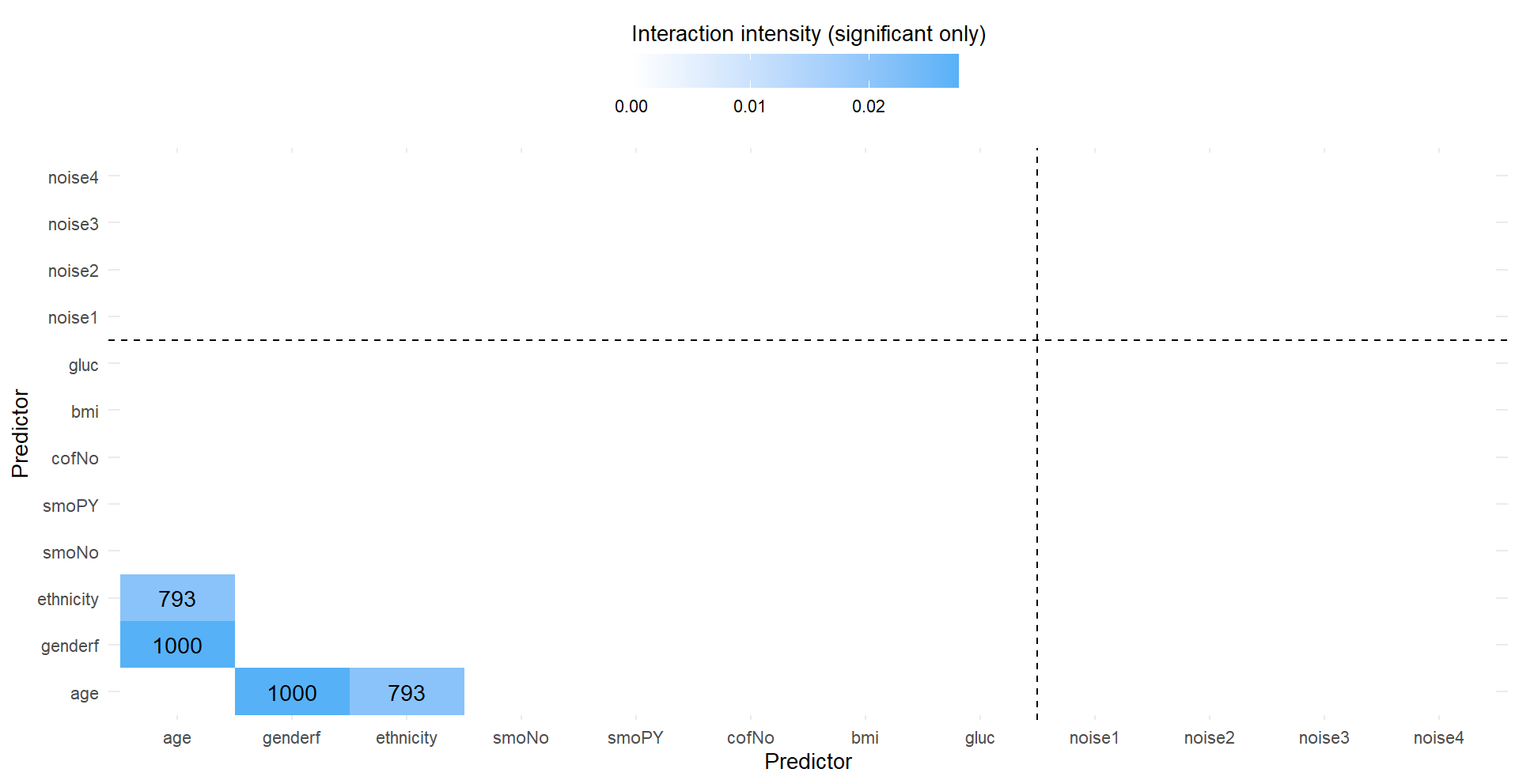}
    \caption{Heatmap of interactions for a RuleSHAP model estimated with Variational Bayes to predict systolic blood pressure from $n=20'000$ training observations. Numbers in the tiles represent how many observations, out of the sample of 1'000, show a significant interaction effect.}
    \label{fig:sbpInter}
\end{figure}

\begin{figure*}[h]
    \centering
    \includegraphics[width=\linewidth]{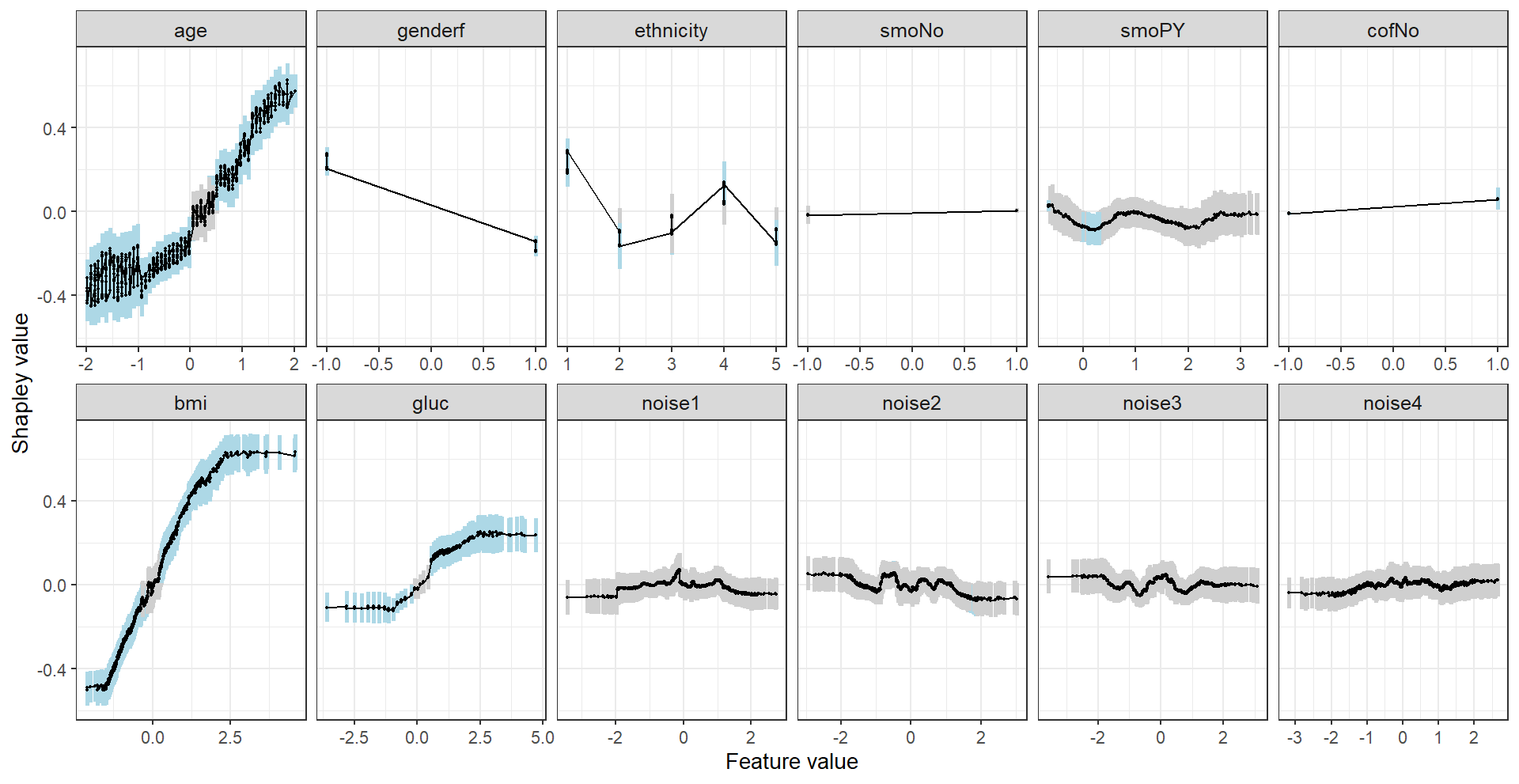}
    \caption{SHAP values for a RuleSHAP model fitted on the HELIUS data to predict systolic blood pressure from $n=10'000$ trianing observations. SHAP values are computed for a sample of 1'000 observations.}
    \label{fig:sbpSHAPN1e4}
\end{figure*}

\begin{figure*}[h]
    \centering
    \includegraphics[width=\linewidth]{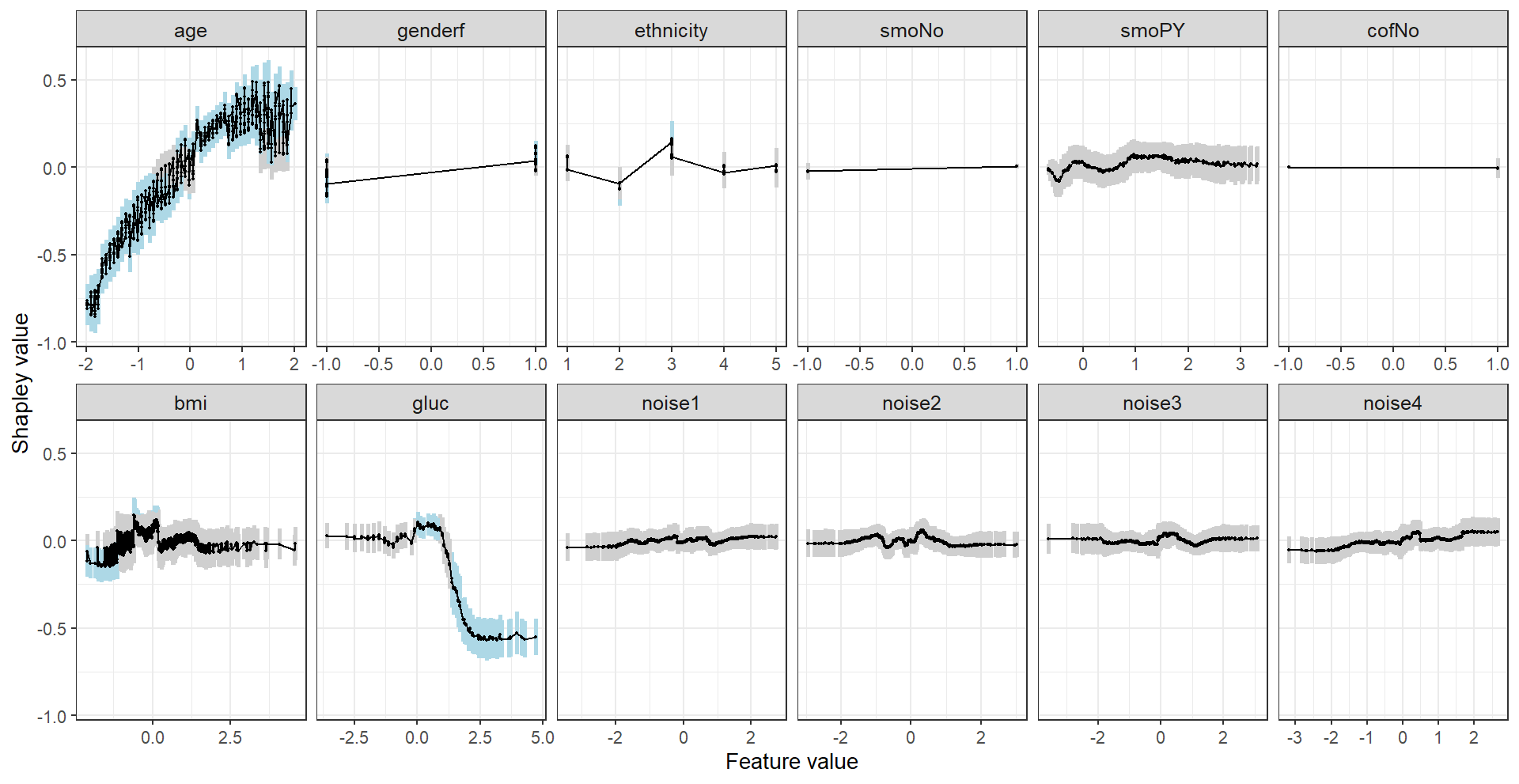}
    \caption{SHAP values for a RuleSHAP model fitted on the HELIUS data to predict cholesterol from $n=10'000$ trianing observations. SHAP values are computed for a sample of 1'000 observations.}
    \label{fig:cholSHAPN1e4}
\end{figure*}

\begin{figure}
    \centering
    \includegraphics[width=\linewidth]{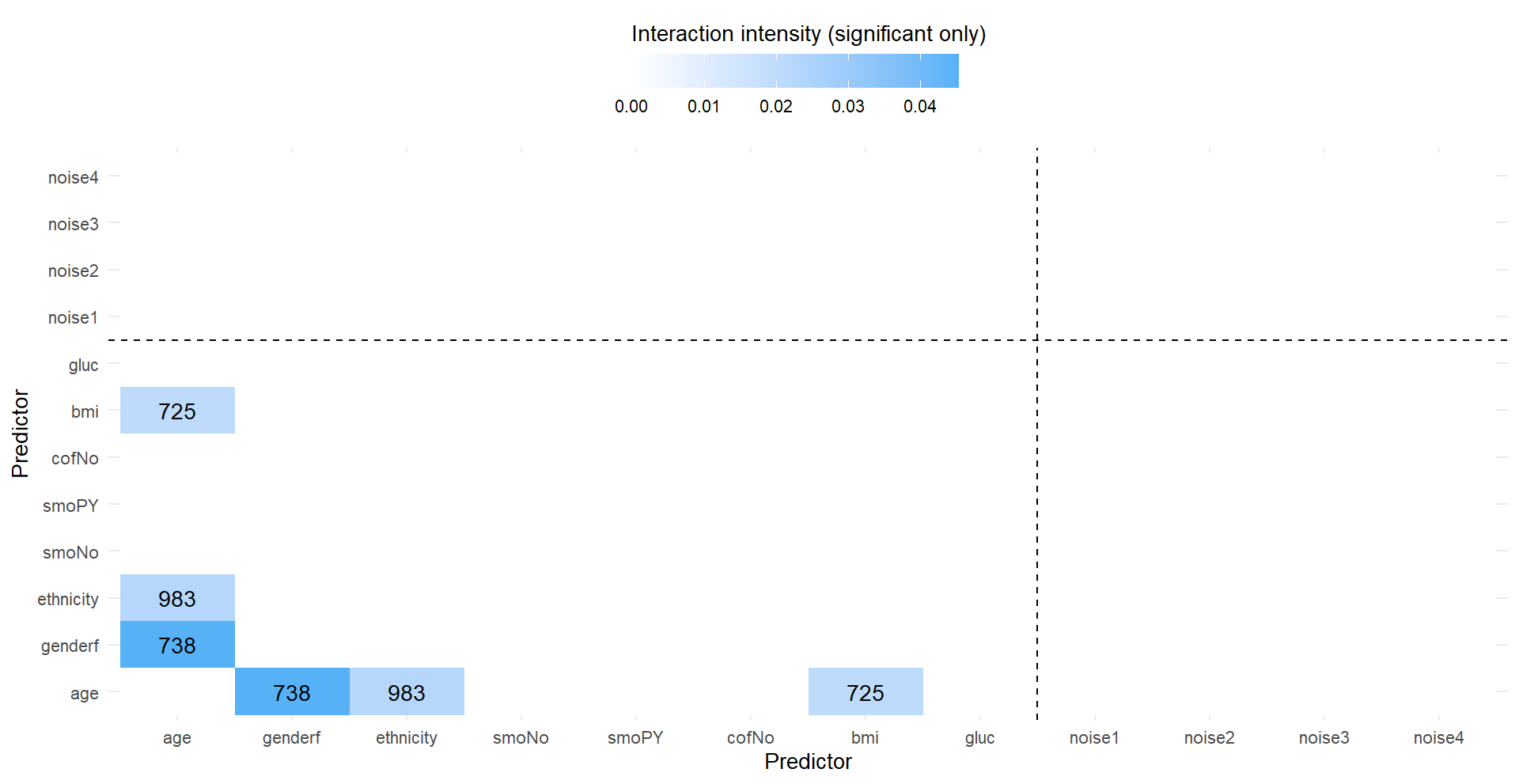}
    \caption{Heatmap of interactions for a RuleSHAP model estimated with Variational Bayes to predict cholesterol from $n=10'000$ training observations. Numbers in the tiles represent how many observations, out of the sample of 1'000, show a significant interaction effect.}
    \label{fig:cholInterN1e4}
\end{figure}

\begin{figure}
    \centering
    \includegraphics[width=\linewidth]{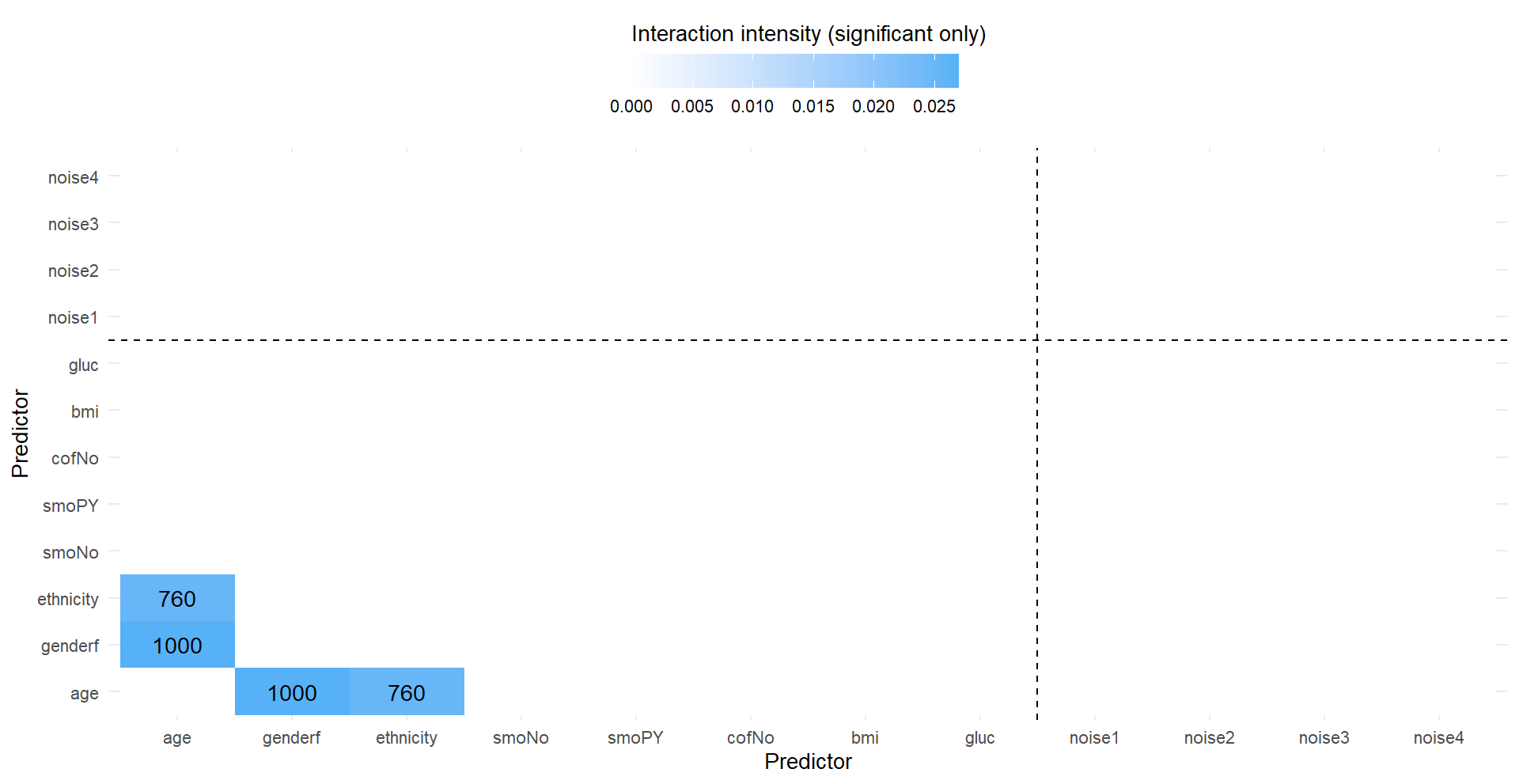}
    \caption{Heatmap of interactions for a RuleSHAP model estimated with Variational Bayes to predict systolic blood pressure from $n=10'000$ training observations. Numbers in the tiles represent how many observations, out of the sample of 1'000, show a significant interaction effect.}
    \label{fig:sbpInterN1e4}
\end{figure}

\FloatBarrier

\section{Optimizing computations with thresholding}

\subsection{Variance estimates of neglected coefficients}
In this section we discuss the approximation introduced in Equation~\ref{eq:threshV} of the main text, where we are interested in estimating the variance of the neglected predictors $\beta_{S'}$. To achieve this, we use the approximation discussed in the main text, where $\mathbb{V}[\beta_{S'}|\beta_{S}]=(X_{S'}^\top X_{S'}+D_{S'})$ is approximately diagonal, and use the law of total variance:
\begin{equation*}
    \begin{aligned}
       \mathbb{V}[\beta_{S'}]&=\mathbb{E}_{\beta_S}[\mathbb{V}[\beta_{S'}|\beta_S]]+\mathbb{V}_{\beta_S}[\mathbb{E}[\beta_{S'}|\beta_S]]\\
       &\approx \mathbb{E}_{\beta_{S}}[\operatorname{Diag}(X_{S'}^\top X_{S'}+D_2)^{-1}]+\mathbb{V}_{\beta_{S}}[\operatorname{Diag}(X_{S'}^\top X_{S'}+D_2)^{-1}X_{S'}^\top (y-X_{S}\beta_{S})]\\
       &=\operatorname{Diag}(X_{S'}^\top X_{S'}+D_2)^{-1}+\mathbb{V}_{\beta_{S}}[\operatorname{Diag}(X_{S'}^\top X_{S'}+D_2)^{-1}X_{S'}^\top X_{S}\beta_{S}]\\
       &=\operatorname{Diag}(X_{S'}^\top X_{S'}+D_2)^{-1}+\operatorname{Diag}(X_{S'}^\top X_{S'}+D_2)^{-1}X_{S'}^\top X_{S}\mathbb{V}_{\beta_{S}}[\beta_{S}]X_{S}^\top X_{S'}\operatorname{Diag}(X_{S'}^\top X_{S'}+D_2)^{-1}\\
       &\approx\operatorname{Diag}(X_{S'}^\top X_{S'}+D_2)^{-1}+\operatorname{Diag}(X_{S'}^\top X_{S'}+D_2)^{-1}X_{S'}^\top X_{S}\big(X_S^\top X_S+D\big)^{-1}X_{S}^\top X_{S'}\operatorname{Diag}(X_{S'}^\top X_{S'}+D_2)^{-1},\\
    \end{aligned}
\end{equation*}
where the operator $\operatorname{diag}()$ returns the vector containing the diagonal entries of a matrix, and the operator $\operatorname{Diag}$ returns the same matrix as the input, but the off-diagonal entries are turned to zero.

We now notice that the Schur complement of $(X_{S}^\top X_{S}+D_S)$ in $(X^\top X+D)$ is:
\begin{equation}
    \label{eq:Schur1}
    (X^\top X+D)/(X_{S}^\top X_{S}+D)=(X_{S'}^\top X_{S'}+D_{S'})-X_{S'}^\top X_{S}(X_{S}^\top X_{S}+D_S)^{-1}X_{S}^\top X_{S'}.
\end{equation}
However, the Schur complement may also be obtained by inverting a matrix, selecting the row/column indices $S'$ and then inverting again. This means that:
\begin{equation}
\label{eq:Schur2}
    \begin{aligned}
        (X^\top X+D)/(X_{S}^\top X_{S}+D)&=\bigg(\Big((X^\top X+D)^{-1}\Big)_{S',S'}\bigg)^{-1}\\
        &=\Big(\mathbb{V}[\beta_{S'}]\Big)^{-1}\\
        &\approx \operatorname{Diag}\big(\mathbb{V}[\beta_{S'}]\big)^{-1}.\\
    \end{aligned}
\end{equation}

Combining Equations~\ref{eq:Schur1}~and~\ref{eq:Schur2},we deduce that:
\begin{equation*}
    X_{S'}^\top X_{S}(X_{S}^\top X_{S}+D_S)^{-1}X_{S}^\top X_{S'} \approx (X_{S'}^\top X_{S'}+D_{S'}) -\operatorname{Diag}\big(\mathbb{V}[\beta_{S'}]\big)^{-1},
\end{equation*}
which in turn allows us to conclude that:
\begin{equation*}
    \begin{aligned}
       \mathbb{V}[\beta_{S'}]&\approx\operatorname{Diag}(X_{S'}^\top X_{S'}+D_2)^{-1}+\operatorname{Diag}(X_{S'}^\top X_{S'}+D_2)^{-1}X_{S'}^\top X_{S}\big(X_S^\top X_S+D\big)^{-1}X_{S}^\top X_{S'}\operatorname{Diag}(X_{S'}^\top X_{S'}+D_2)^{-1}\\
       &\approx\operatorname{Diag}(X_{S'}^\top X_{S'}+D_2)^{-1}\\
       &\qquad\qquad+\operatorname{Diag}(X_{S'}^\top X_{S'}+D_2)^{-1}\Big((X_{S'}^\top X_{S'}+D_{S'}) -\operatorname{Diag}\big(\mathbb{V}[\beta_{S'}]\big)^{-1}\Big)\operatorname{Diag}(X_{S'}^\top X_{S'}+D_2)^{-1}.\\
    \end{aligned}
\end{equation*}

The diagonal entries of $\mathbb{V}[\beta_{S'}]$ are thus easy to compute recursively:
\begin{equation*}
    \begin{aligned}
       \operatorname{diag}(\mathbb{V}[\beta_{S'}])&\approx\operatorname{diag}(X_{S'}^\top X_{S'}+D_2)^{-1}+\Big(\operatorname{diag}(X_{S'}^\top X_{S'}+D_{S'})-\operatorname{diag}\big(\mathbb{V}[\beta_{S'}]\big)^{-1}\Big)\oslash\operatorname{diag}(X_{S'}^\top X_{S'}+D_2)^{2}.\\
       &= 2 \cdot \operatorname{diag}(X_{S'}^\top X_{S'}+D_2)^{-1}-\Big(\operatorname{diag}(\mathbb{V}[\beta_{S'}])\cdot\operatorname{diag}(X_{S'}^\top X_{S'}+D_2)^{2}\Big)^{-1}.\\
    \end{aligned}
\end{equation*}

\subsection{Variance estimates of the predicted outcome}

Estimating the variance $\mathbb{V}[X\beta]$ is needed both to estimate the CPO and for non-linear regression. If thresholding is not used, then it may be straightforwardly estimated as:

\begin{equation}
\label{eq:varyhat}
    \begin{aligned}
         \mathbb{V}[X\beta]&=X\mathbb{V}[\beta]X^\top\\
         &=X\big(X^\top X+D\big)^{-1}X^\top\\
         &=X\big(D^{-1}X^\top X+I\big)^{-1}D^{-1}X^\top\\         &=\big(XD^{-1}X^\top+I\big)^{-1}XD^{-1}X^\top\\.
    \end{aligned}
\end{equation}

Because we are only interested in the diagonal entries of $\mathbb{V}[\beta]$, this may be computed efficiently by first solving $\big(XD^{-1}X^\top+I\big)^{-1}XD^{-1}$ and then computing the scalar products between its $n$ rows and the $n$ columns of $X^\top $.\par

However, if thresholding is used, then the expression in Equation~\ref{eq:varyhat} is not available, because we are only able to compute $\big(X_SD_S^{-1}X_S^\top+I\big)^{-1}$, and thus $\mathbb{V}[X_S\beta_S]$. We therefore assume independence between $\beta_S$ and $\beta_{S'}$, and estimate $\mathbb{V}[X\beta]$ as:
\begin{equation}
\label{eq:crudeVyhat}
\begin{aligned}
    \mathbb{V}[X\beta]&\approx \mathbb{V}[X_S\beta_S]+\mathbb{V}[X_{S'}\beta_{S'}]\\
    &\approx \big(X_SD_S^{-1}X_S^\top+I\big)^{-1}X_SD_S^{-1}X_S^\top+X_{S'}Diag(\mathbb{V}[\beta_{S'}])X_{S'},
\end{aligned}
\end{equation}
where $\mathbb{V}[\beta_{S'}]$ uses the current estimates of the variance for the coefficients $\beta_{S'}$. To compensate for this crude approximation, we note that the trace of $\mathbb{V}[X\beta]$ corresponds to the estimated degrees of freedom:
\begin{equation}
\label{eq:trace}
    \begin{aligned}
        \operatorname{tr}\big(\mathbb{V}[X\beta]\big) &= \operatorname{tr}\big(X(X^\top X+D)^{-1}X^\top\big)\\
        &= \operatorname{tr}\big(X^\top X(X^\top X+D)^{-1}\big)\\
        &= \operatorname{tr}\big(I-D(X^\top X+D)^{-1}\big)\\
        &= p-\sum_{k=1}^{p}D_k\mathbb{V}[\beta_k].\\
    \end{aligned}
\end{equation}

We can therefore use the crude approximation from Equation~\ref{eq:crudeVyhat} to gauge the magnitude of the entries of $\operatorname{diag}(\mathbb{V}[X\beta])$, and then rescale it so that the sum of its entries equals the trace in Equation~\ref{eq:trace}.

\section{Implementation details}
Here we discuss the implementation of the full, hierarchical horseshoe regression. As in the main text (Equation~\ref{eq:RuleFitLinearEq}), the coefficient vector $\beta$ is split into two sub-vectors $a$ and $b$, representing the coefficients of the rule terms and linear terms respectively. We therefore use the notation:
\begin{equation*}
    \beta=\begin{pmatrix}
        a\\
        b
    \end{pmatrix},\qquad\qquad X=\begin{pmatrix}
        X_R & X_L
    \end{pmatrix}, \qquad\qquad q_{\beta,\sigma^2}(\beta,\sigma^2)=q_{a,b,\sigma^2}(a,b,\sigma^2).
\end{equation*}

\subsection{VB distributions}
\label{VBAlgo}
The Variational Bayes algorithm consists of a sequence of updated marginal distributions $q_\cdot(\cdot)$. For the case of linear regression, the VB approximation takes the form:
\begin{equation*}
\pi(a,b,\sigma^2,\lambda,\gamma,\tau,\tau_L,\tau_R|X,y) \approx q_{a,b,\sigma^2}(a,b,\sigma^2) \prod_{k=1}^{p_R}q_{\lambda_k}(\lambda_k) \cdot \prod_{j=1}^{p_L}q_{\gamma_j}(\gamma_j) \cdot q_{\tau,\tau_L,\tau_R}(\tau,\tau_L,\tau_R).
\end{equation*}
The joint distribution of the coefficients $a,b$ and the error variance $\sigma^2$ is updated as follows:
\begin{equation*}
    \begin{aligned}
        q_{a,b,\sigma^2}(a,b,\sigma^2) &\propto \exp\Big(\mathbb{E}\big[\log\big(\pi(a,b,\sigma^2,\lambda,\gamma,\tau,\tau_L,\tau_R|X,y)\big)\big|a,b,\sigma^2\big]\Big)\\
        &\propto \exp\Big(\mathbb{E}\Big[-\frac{n+p+2}{2}\log(\sigma^2)
        -\sum_{k=1}^{p_R} \frac{a_k^2}{2\sigma^2\tau^2\tau_R^2\lambda_k^2}-\sum_{j=1}^{p_L} \frac{b_j^2}{2\sigma^2\tau^2\tau_L^2\gamma_j^2}-\frac{||y-X_Ra-X_Lb||^2}{2\sigma^2}\Big|a,b,\sigma^2\Big]\Big)\\
        &\propto \frac{1}{(\sigma^2)^{\frac{n+p+2}{2}}}\exp\Big(
        -\frac{\sum_{k=1}^{p_R} a_k^2\mathbb{E}[\lambda_k^{-2}]\mathbb{E}[\tau^{-2}\tau_{R}^{-2}]+\sum_{j=1}^{p_L} b_j^2\mathbb{E}[\gamma_j^{-2}]\mathbb{E}[\tau^{-2}\tau_{L}^{-2}]}{2\sigma^2}\\
        &\qquad\qquad\qquad-\frac{||y-X_Ra-X_Lb||^2}{2\sigma^2}\Big).
    \end{aligned}
\end{equation*}
The distribution of a local shrinkage parameter $\lambda_k$ is updated as follows:
\begin{equation*}
    \begin{aligned}
        q_{\lambda_k}(\lambda_k) &\propto \exp\Big(\mathbb{E}\big[\log\big(\pi(a,b,\sigma^2,\lambda,\gamma,\tau,\tau_L,\tau_R|X,y)\big)\big|\lambda_k\big]\Big)\\
        &\propto \exp\Big(-\log\big(\lambda_k \cdot (1+\lambda_k^2)\big)-\mathbb{E}\Big[\frac{a_k^2}{2\sigma^2\tau^2\tau_R^2\lambda_k^2}\Big|\lambda_k\Big]\Big)\\
        &=\frac{1}{\lambda_k \cdot (1+\lambda_k^2)}\exp\Big(\frac{\mathbb{E}[a_k^2\sigma^{-2}]\mathbb{E}[\tau^{-2}\tau_{R}^{-2}]}{2\lambda_k^2}\Big).\\
    \end{aligned}
\end{equation*}
The distribution of the parameters $\gamma_1,\ldots,\gamma_p$ is updated analogously:
\begin{equation*}
        q_{\gamma_j}(\gamma_j) \propto \frac{1}{\gamma_j \cdot (1+\gamma_j^2)}\exp\Big(\frac{\mathbb{E}[b_j^2\sigma^{-2}]\mathbb{E}[\tau^{-2}\tau_{L}^{-2}]}{2\gamma_j^2}\Big).\\
\end{equation*}
Lastly, the distribution $q_{\tau,\tau_L,\tau_R}$ which models the global shrinkages is updated as follows:
\begin{equation*}
        \begin{aligned}
            q_{\tau,\tau_L,\tau_R}(\tau,\tau_L,\tau_R) &\propto \exp\Big(\mathbb{E}\big[\log\big(\pi(a,b,\sigma^2,\lambda,\gamma,\tau,\tau_L,\tau_R|X,y)\big)\big|\tau,\tau_L,\tau_R\big]\Big)\\
        &\propto \exp\Big(-\log\big(\tau^{p}\tau_L^{p_L}\tau_R^{p_R} \cdot (1+\tau^2)\cdot (1+\tau_L^2)\cdot (1+\tau_R^2)\big)\\
        &\qquad\qquad-\mathbb{E}\Big[\sum_{k=1}^{p_R} \frac{a_k^2}{2\sigma^2\tau^2\tau_R^2\lambda_k^2}+\sum_{j=1}^{p_L} \frac{b_j^2}{2\sigma^2\tau^2\tau_L^2\gamma_j^2}\Big|\tau,\tau_L,\tau_R\Big]\Big)\\
        &= \frac{\exp\Big(- \frac{\sum_{k=1}^{p_R}\mathbb{E}[a_k^2\sigma^{-2}]\mathbb{E}[\lambda_k^{-2}]}{2\tau^2\tau_R^2}-\frac{\sum_{j=1}^{p_L}\mathbb{E}[b_j^2\sigma^{-2}]\mathbb{E}[\gamma_j^{-2}]}{2\tau^2\tau_L^2}\Big)}{\tau^{p}\tau_L^{p_L}\tau_R^{p_R} \cdot (1+\tau^2)\cdot (1+\tau_L^2)\cdot (1+\tau_R^2)}.\\
        \end{aligned}
\end{equation*}

\subsection{Estimating expectations}
At each step of the VB algorithm, the distributions are updated as discussed in the previous subsection. Across all updates, only the following quantities are used at every iteration:
\begin{gather*}
    \mathbb{E}[a_k^2\sigma^{-2}], \qquad \mathbb{E}[b_k^2\sigma^{-2}], \qquad \mathbb{E}[\sigma^{-2}], \qquad \mathbb{E}[\lambda_k^{-2}], \qquad \mathbb{E}[\gamma_j^{-2}],\\
    \mathbb{E}[\tau^{-2}\tau_L^{-2}], \qquad \mathbb{E}[\tau^{-2}\tau_R^{-2}]. 
\end{gather*}
Once the algorithm has converged, it also needs to output $\mathbb{E}[\beta]$ and $\mathbb{V}[\beta]$. We proceed to list how each of these expectations is computed.

\subsubsection{Coefficients and error variance}
We show how $\mathbb{E}[a_k^2\sigma^{-2}]$ may be calculated, but the computation of $\mathbb{E}[b_k^2\sigma^{-2}]$ is analogous. We rely on the fact that, conditionally on $\sigma^2$, the coefficient vector $\beta=\begin{pmatrix}
    a \\ b
\end{pmatrix}$ follows a normal distribution:
\begin{equation*}
        q_{a,b,\sigma^2}(a,b,\sigma^2)\Big|_{\sigma^2=\sigma^2} \propto \frac{1}{(\sigma^2)^{\frac{n+p+2}{2}}}\exp\Bigg(
        -\frac{\Big(\begin{pmatrix}
            a\\b
        \end{pmatrix}-\mu\Big)^\top \Sigma^{-1} \Big(\begin{pmatrix}
            a\\b
        \end{pmatrix}-\mu\Big)}{2\sigma^2}\Bigg),
\end{equation*}
where:
\begin{equation*}
\begin{gathered}
    \Sigma=(X^\top X+D)^{-1}, \qquad\qquad \mu=\Sigma X^\top y, \qquad \qquad X=\begin{pmatrix}
        X_R &X_L
    \end{pmatrix},\\
    D=\begin{pmatrix}
        \mathbb{E}[\lambda_k^{-2}]\mathbb{E}[\tau^{-2}\tau_{R}^{-2}] & \cdots & 0\\
        \vdots & \ddots & \vdots \\
        0& \cdots & \mathbb{E}[\gamma_j^{-2}]\mathbb{E}[\tau^{-2}\tau_{R}^{-2}]
    \end{pmatrix}.
\end{gathered}
\end{equation*}
This allows us to use the law of total expectation:
\begin{equation*}
    \begin{aligned}
        \mathbb{E}[a_k^2\sigma^{-2}]&=\mathbb{E}_{\sigma^2}\big[\mathbb{E}_{a}[a_k^2\sigma^{-2}|\sigma^2]\big]\\
        &=\mathbb{E}_{\sigma^2}\Big[\mathbb{E}_{a}[a_k^2|\sigma^2]\sigma^{-2}\Big]\\
        &=\mathbb{E}_{\sigma^2}\Big[\big(\mathbb{E}_{a}[a_k|\sigma^2]^2+\mathbb{V}_{a}[a_k|\sigma^2]\big)\sigma^{-2}\Big]\\
        &=\mathbb{E}_{\sigma^2}\Big[\big(\mu_k^2+\sigma^2\Sigma_{k,k}\big)\sigma^{-2}\Big]\\
        &=\mu_k^2 \cdot \mathbb{E}_{\sigma^2}[\sigma^{-2}]+\Sigma_{k,k}.
    \end{aligned}
\end{equation*}
The marginal expectation $\mathbb{E}_{\sigma^2}[\sigma^{-2}]$ may be obtained by noticing that, marginally, $\sigma^2$ follows an inverse-gamma distribution. This may be seen by integrating $a,b$ out of $q_{a,b,\sigma^2}$:
\begin{equation*}
    \begin{aligned}
        \int_{\mathbb{R}^{p}}q(a,b,\sigma^2)dadb&\propto\int_{\mathbb{R}^{p}}\frac{1}{(\sigma^2)^{\frac{n+p+2}{2}}}\exp\Big(
        -\frac{\begin{pmatrix}
        a\\b
    \end{pmatrix}^\top D\begin{pmatrix}
        a\\b
    \end{pmatrix}+||y-X_Ra-X_Lb||^2}{2\sigma^2}\Big)dadb\\
    &=\int_{\mathbb{R}^{p}}\frac{1}{(\sigma^2)^{\frac{n+p+2}{2}}}\exp\Big(
        -\frac{\beta^\top D\beta+||y-X\beta||^2}{2\sigma^2}\Big)d\beta\\
        &\propto\frac{\exp(\frac{||y||^2-y^\top X\mu}{2\sigma^2})}{(\sigma^2)^{\frac{n+2}{2}}}\int_{\mathbb{R}^{p}}\frac{1}{(\sigma^2)^{\frac{p}{2}}}\exp\Big(
-\frac{\big(\beta-\mu\big)^\top \Sigma^{-1} \big(\beta-\mu\big)}{2\sigma^2}\Big)d\beta\\
        &\propto\frac{\exp(\frac{||y||^2-y^\top X\mu}{2\sigma^2})}{(\sigma^2)^{\frac{n+2}{2}}}.
    \end{aligned}
\end{equation*}
These manipulations used the fact that, for $\Sigma,\mu$ as defined above, we have:
\begin{equation*}
    (\beta-\mu)^\top \Sigma^{-1}(\beta-\mu)=\beta^\top D\beta+||y-X\beta||^2-||y||^2+y^\top X\mu.
\end{equation*}
Knowing that $\sigma^2$ marginally follows an inverse-gamma distribution with $n/2$ degrees of freedom allows to conclude that $\sigma^{-2}$ follows a gamma distribution, therefore its expectation is:
\begin{equation*}
    \mathbb{E}_{\sigma^2}[\sigma^{-2}]=\frac{n}{||y||^2-y^\top X\mu}.
\end{equation*}

Similarly, one may show that $\beta=\begin{pmatrix}
    a\\b
\end{pmatrix}$ marginally follows a Student's-$t$ distribution with $n$ degrees of freedom:
\begin{equation*}
    \begin{aligned}
        \int_{\mathbb{R}^{p}}q(a,b,\sigma^2)d\sigma^2&\propto\int_{\mathbb{R}^{p}}\frac{1}{(\sigma^2)^{\frac{n+p+2}{2}}}\exp\Big(
        -\frac{\begin{pmatrix}
        a\\b
    \end{pmatrix}^\top D\begin{pmatrix}
        a\\b
    \end{pmatrix}+||y-X_Ra-X_Lb||^2}{2\sigma^2}\Big)d\sigma^2\\
    &=\int_{\mathbb{R}^{p}}\frac{1}{(\sigma^2)^{\frac{n+p+2}{2}}}\exp\Big(
        -\frac{\beta^\top D\beta+||y-X\beta||^2}{2\sigma^2}\Big)d\sigma^2\\
    & = \frac{\Gamma(\frac{n+p}{2})}{\Bigg(\frac{1}{2}\beta^\top D\beta+\frac{1}{2}||y-X\beta||^2\Bigg)^{(n+p)/2}}\\
    & = \frac{\Gamma(\frac{n+p}{2})}{\Bigg(\frac{1}{2}(\beta-\mu)^\top \Sigma^{-1}(\beta-\mu)+\frac{1}{2}||y||^2-\frac{1}{2}y^\top X\mu\Bigg)^{(n+p)/2}}\\
    & \propto \frac{1}{\Bigg(\frac{1}{n}(\beta-\mu)^\top \Big(\frac{||y||^2-y^\top X\mu}{n}\cdot \Sigma\Big)^{-1}(\beta-\mu)+1\Bigg)^{(n+p)/2}}.\\
    \end{aligned}
\end{equation*}
This allows the algorithm to produce the final estimates for the expectation and variance of the coefficients.

\subsubsection{Global and local shrinkage parameters}
Both expectations $\mathbb{E}[\lambda_k^{-2}]$ and $\mathbb{E}[\gamma_j^{-2}]$ are computed following the approach proposed by \cite{Gino}, where integrals are computed exactly using the Exponential integral function.\par
For the case of the global shrinkage parameters, it is mathematically possible to do the same and to obtain the required expectations by factoring $q_{\tau,\tau_L,\tau_R}=q_{\tau}q_{\tau_L}q_{\tau_R}$. More specifically, one can prove by induction that, for any positive real number $\alpha$ and even number $p$:
\begin{equation*}
    \int_{0}^{+\infty}\frac{\exp(-\alpha/\tau^2)}{\tau^{p+1}(1+\tau^2)}d\tau=\frac{(-1)^{p/2+1}}{2}\Big(\sum_{\ell=1}^{p/2}(-1)^\ell\frac{(\ell-1)!}{\alpha^\ell}+\exp(\alpha)E_1(\alpha)\Big),
\end{equation*}
where $E_1$ is the exponential integral function.
However, this expression is extremely unstable to compute numerically. For this reason, it is easier to view the integrals required to compute $\mathbb{E}[\tau^{-2}\tau_L^{-2}]$ and $\mathbb{E}[\tau^{-2}\tau_R^{-2}]$ as approximated by sample means. To illustrate this approach, we focus on $\mathbb{E}[\tau^{-2}\tau_L^{-2}]$, but the computation of $\mathbb{E}[\tau^{-2}\tau_R^{-2}]$ is analogous. 
For convenience, let us use the following notation:
\begin{equation*}
    A := \sum_{k=1}^{p_R}\mathbb{E}[a_k^2\sigma^{-2}]\mathbb{E}[\lambda_k^{-2}],
    \qquad \qquad \qquad B:=\sum_{j=1}^{p_L}\mathbb{E}[b_j^2\sigma^{-2}]\mathbb{E}[\gamma_j^{-2}]
\end{equation*}
and thus write:
\begin{equation*}
    q_{\tau,\tau_L,\tau_R}(\tau,\tau_L,\tau_R) \propto  \frac{\exp\Big(- \frac{A}{2\tau^2\tau_R^2}-\frac{B}{2\tau^2\tau_L^2}\Big)}{\tau^{p}\tau_L^{p_L}\tau_R^{p_R} \cdot (1+\tau^2)\cdot (1+\tau_L^2)\cdot (1+\tau_R^2)}.\\
\end{equation*}
We write the expectation as:
\begin{equation}
\label{eq:EtauL}
        \mathbb{E}[\tau^{-2}\tau_L^{-2}] = \frac{\int_{(0,+\infty)^3}\tau^{-2}\tau_L^{-2} \cdot q_{\tau,\tau_L,\tau_R}(\tau,\tau_L,\tau_R) d\tau d\tau_Rd\tau_L}{\int_{(0,+\infty)^3} q_{\tau,\tau_L,\tau_R}(\tau,\tau_L,\tau_R) d\tau d\tau_Rd\tau_L}=:\frac{I}{J},
\end{equation}
and aim to estimate the two integrals separately. The integral in the denominator may be re-written by performing the variable change:
\begin{equation*}
    x=\tau^{-2}, \qquad y=\tau^{-2}\tau_L^{-2} \qquad z=\tau^{-2}\tau_R^{-2},
\end{equation*}
and thus becomes:
\begin{align*}
    J&=\int_{(0,+\infty)^3} \frac{y^{p_L/2}z^{p_R/2}}{(1+1/x)(1+x/y)(1+x/z)}e^{-A y}e^{-B z} \cdot \Big(-\frac{1}{8yz\sqrt{xyz}}\Big) dxdydz \\
    &=-\frac{1}{8}\int_{(0,+\infty)^3} \frac{x^{1/2}y^{p_L/2-1/2}z^{p_R/2-1/2}}{(1+x)(x+y)(x+z)}e^{-A y}e^{-B z} dxdydz \\
    &=-\frac{1}{8}\int_{(0,+\infty)^2}y^{p_L/2-1/2}z^{p_R/2-1/2}e^{-A y}e^{-B z}\Bigg(\int_{0}^{+\infty} \frac{x^{1/2}}{(1+x)(x+y)(x+z)}e^{-A y}e^{-B z} dx\Bigg)dydz \\
    &=-\frac{1}{8}\int_{(0,+\infty)^2}y^{p_L/2-1/2}z^{p_R/2-1/2}e^{-A y}e^{-B z}\Bigg(\pi \cdot \frac{y-z+\sqrt{y}(z-1)-\sqrt{z}(y-1)}{(z-1)(y-1)(z-y)}\Bigg)dydz \\
    &=-\frac{1}{8}\pi \cdot \frac{\Gamma(\frac{p_L+1}{2})}{A^{(p_L+1)/2}}\frac{\Gamma(\frac{p_R+1}{2})}{B^{(p_R+1)/2}}\mathbb{E}_{y \sim \Gamma(\frac{p_L+1}{2},A), z \sim \Gamma(\frac{p_R+1}{2},B)}\Big[\frac{y-z+\sqrt{y}(z-1)-\sqrt{z}(y-1)}{(z-1)(y-1)(z-y)}\Big]    
\end{align*}
The integral in the numerator may be treated analogously to conclude:
\begin{equation}
\label{eq:NormConstTau}
\begin{aligned}
    I&=-\frac{1}{8}\int_{(0,+\infty)^3} \frac{x^{1/2}y^{p_L/2+1/2}z^{p_R/2-1/2}}{(1+x)(x+y)(x+z)}e^{-A y}e^{-B z} dxdydz \\
    &=-\frac{1}{8}\pi \cdot \frac{\Gamma(\frac{p_L}{2}+1)}{A^{p_L/2+1}}\frac{\Gamma(\frac{p_R}{2})}{B^{p_R/2}}\mathbb{E}_{y \sim \Gamma(\frac{p_L}{2}+1,A), z \sim \Gamma(\frac{p_R}{2},B)}\Big[\frac{\sqrt{yz}(z-y)-\sqrt{z}(z-1)+\sqrt{y}(y-1)}{(z-1)(y-1)(z-y)}\Big]
\end{aligned}
\end{equation}
We therefore compute the expectation in Equation~\ref{eq:EtauL} by drawing 10'000 samples $y \sim \Gamma(\frac{p_L}{2}+1,1)$ and as many samples $z \sim \Gamma(\frac{p_R}{2},1)$. We do this once, before the algorithm starts. Then, at every iteration, we rescale the samples by $A$ and $B$ respectively, and use them to compute the integrals above as sample means.

\subsection{AFT regression}
\label{subsec:AFT}
For the case of survival time modeling, the posterior is re-formulated to include the unobserved times-to-event, for the observations where censoring occurs. Let $\mathcal{C}$ denote the set of indices of the observations that were censored. For these observations, we observe the censoring time $y_i$ rather than the true time-to-event $t^{(cen)}_i$. For the remaining indices $\mathcal{C}'$, $y_i$ denotes the actual observed time-to-event. We thus formulate the posterior as:
\begin{align*}
\pi(a,b,t^{(cen)},\sigma^2,\lambda,\gamma,\tau,\tau_L,\tau_R|X,y) &\propto \frac{1}{\sigma^n}\exp\Bigg(
\frac{\Bigg|\Bigg|\begin{pmatrix}
    \log(t_{\mathcal{C}}^{(cen)})\\
    \log(y_{\mathcal{C'}})
\end{pmatrix}-X_Ra-X_Lb\Bigg|\Bigg|^2}{2\sigma^2}\Bigg)\\
& \qquad\qquad  \cdot \mathbb{I}(t^{(cen)}_i>y_i \,\,\, \forall i \in \mathcal{C}) \cdot \pi(a,b,\sigma^2,\lambda,\gamma,\tau,\tau_L,\tau_R).
\end{align*}

We approximate it as:

\begin{equation*}
\pi(a,b,t^{(cen)},\sigma^2,\lambda,\gamma,\tau,\tau_L,\tau_R|X,y) \approx q_{a,b,\sigma^2}(a,b,\sigma^2) \prod_{i\in \mathcal{C}}q_{t^{(cen)}_i}(t^{(cen)}_i)\prod_{k=1}^{p_R}q_{\lambda_k}(\lambda_k) \cdot \prod_{j=1}^{p_L}q_{\gamma_j}(\gamma_j) \cdot q_{\tau,\tau_L,\tau_R}(\tau,\tau_L,\tau_R).
\end{equation*}
This setting is very similar to the one of linear regression on the log-time scale, except for the introduction of $t^{(cen)}$. The distributions and updates of the global and local shrinkage parameters remain the same, as the newly added terms do not contain any shrinkage parameter. However, $q_{a,b,\sigma^2}$ now takes a different form:
\begin{equation*}
    \begin{aligned}
        q_{a,b,\sigma^2}(a,b,\sigma^2) &\propto \exp\Big(\mathbb{E}\big[\log\big(\pi(a,b,t^{(cen)},\sigma^2,\lambda,\gamma,\tau,\tau_L,\tau_R|X,y)\big)\big|a,b,\sigma^2\big]\Big)\\
        &\propto \exp\Bigg(\mathbb{E}\Big[-\frac{n+p+2}{2}\log(\sigma^2)
        -\sum_{k=1}^{p_R} \frac{a_k^2}{2\sigma^2\tau^2\tau_R^2\lambda_k^2}-\sum_{j=1}^{p_L} \frac{b_j^2}{2\sigma^2\tau^2\tau_L^2\gamma_j^2}\\
        & \qquad \qquad -\frac{\Big|\Big|\begin{pmatrix}
    \log(t_{\mathcal{C}}^{(cen)})\\
    \log(y_{\mathcal{C'}})
\end{pmatrix}-X_Ra-X_Lb\Big|\Big|^2}{2\sigma^2}\Big|a,b,\sigma^2\Big]\Bigg)\\
        &\propto \frac{1}{(\sigma^2)^{\frac{n+p+2}{2}}}\exp\Bigg(
        -\frac{\sum_{k=1}^{p_R} a_k^2\mathbb{E}[\lambda_k^{-2}]\mathbb{E}[\tau^{-2}\tau_{R}^{-2}]+\sum_{j=1}^{p_L} b_j^2\mathbb{E}[\gamma_j^{-2}]\mathbb{E}[\tau^{-2}\tau_{L}^{-2}]}{2\sigma^2}\\
        & \qquad \qquad \qquad \qquad -\frac{\Big|\Big|\begin{pmatrix}
    \mathbb{E}[\log(t_{\mathcal{C}}^{(cen)})]\\
    \log(y_{\mathcal{C'}})
\end{pmatrix}-X_Ra-X_Lb\Big|\Big|^2+\sum_{i \in \mathcal{C}}\mathbb{V}[\log(t_{i}^{(cen)})]}{2\sigma^2}\Bigg)\\
    \end{aligned}
\end{equation*}

This is the same distribution as in the linear case, except for two differences:
\begin{itemize}
    \item[-] The value of the unobserved outcome is imputed with $\mathbb{E}[\log(t_{\mathcal{C}}^{(cen)})]$.
    \item[-] The distribution $q_{a,b,\sigma^2}$ now contains the multiplicative factor $\exp(-\frac{\sum_{i \in \mathcal{C}}\mathbb{V}[\log(t_{i}^{(cen)})]}{2\sigma^2})$. This only affects the shape of the marginal distribution of $\sigma^2$, meaning that its new expectation is:
    \begin{equation*}
    \mathbb{E}[\sigma^{-2}]=\frac{n}{\Big|\Big|\begin{pmatrix}
    \mathbb{E}[\log(t_{\mathcal{C}}^{(cen)})]\\
    \log(y_{\mathcal{C'}})
\end{pmatrix}\Big|\Big|^2-\begin{pmatrix}
    \mathbb{E}[\log(t_{\mathcal{C}}^{(cen)})]\\
    \log(y_{\mathcal{C'}})
\end{pmatrix}^\top (X_Ra+X_Lb)+\sum_{i \in \mathcal{C}}\mathbb{V}[\log(t_{i}^{(cen)})]}.
\end{equation*}
This also affects the expectations $\mathbb{E}[a_k^2\sigma^{-2}]$ and $\mathbb{E}[b_j^2\sigma^{-2}]$ accordingly.
\end{itemize}
All other distributions and expectations remain exactly identical to the linear case.\par

This algorithm requires to compute the two new quantities $\mathbb{E}[\log(t_{i}^{(cen)})]$ and $\mathbb{V}[\log(t_{i}^{(cen)})]$. These are easily available once we notice that $t_{i}^{(cen)}$ follows a truncated log-normal distribution:

\begin{equation*}
    \begin{aligned}
        q_{t_i^{(cen)}}(t_i^{(cen)}) &\propto \exp\Big(\mathbb{E}\big[\log\big(\pi(a,b,t^{(cen)},\sigma^2,\lambda,\gamma,\tau,\tau_L,\tau_R|X,y)\big)\big|t^{(cen)}\big]\Big)\\
        &\propto \exp\Bigg(\mathbb{E}\Big[ -\frac{\big(\log(t_{i}^{(cen)})-X_{R,i}a-X_{L,i}b\big)^2}{2\sigma^2}+\log(\mathbb{I}(t^{(cen)}_i > y_i))\Big|t^{(cen)}\Big]\Bigg)\\
        &= \exp\Bigg(\mathbb{E}\Big[ -\frac{\big(\log(t_{i}^{(cen)})-X\beta\big)^2}{2\sigma^2}+\log(\mathbb{I}(t^{(cen)}_i > y_i))\Big|t^{(cen)}\Big]\Bigg)\\
        &\propto \exp\Bigg(-\frac{\big(\log(t_{i}^{(cen)})-X\mu\big)^2}{2\mathbb{E}[\sigma^{-2}]^{-1}}\Bigg) \cdot \mathbb{I}(t^{(cen)}_i > y_i).\\
    \end{aligned}
\end{equation*}

\subsection{Logistic regression}
\label{subsec:logistic}
Logistic regression also expands the posterior distribution by adding auxiliary variables:

\begin{align*}
\pi(a,b,\omega,\lambda,\gamma,\tau,\tau_L,\tau_R|X,y) &\propto \exp\bigg(
(y-0.5)^\top (X_Ra+X_Lb)-\frac{(X_Ra+X_Lb)^\top \Omega(X_Ra+X_Lb)}{2}\bigg)\\
& \qquad\qquad  \cdot \, p(\omega_1) \cdots p(\omega_n) \cdot \pi(a,b,\lambda,\gamma,\tau,\tau_L,\tau_R)\\
 &= \exp\bigg(
(y-0.5)^\top X\beta-\frac{(X\beta)^\top \Omega(X\beta)}{2}\bigg) \cdot \, p(\omega_1) \cdots p(\omega_n) \cdot \pi(a,b,\lambda,\gamma,\tau,\tau_L,\tau_R),
\end{align*}

where $p(\omega_i)$ denotes the prior distribution of $\omega_i$ (Polya Gamma distribution, $\omega_i \sim PG(1,0)$; see \cite{polson2013bayesian} for more details) and $\Omega$ is the diagonal matrix with diagonal entries $\omega_1,\ldots,\omega_n$.
We approximate the extended density distribution as:
\begin{equation*}
\pi(a,b,\omega,\lambda,\gamma,\tau,\tau_L,\tau_R|X,y) \approx q_{a,b}(a,b) q_{\omega}(\omega)\prod_{k=1}^{p_R}q_{\lambda_k}(\lambda_k) \cdot \prod_{j=1}^{p_L}q_{\gamma_j}(\gamma_j) \cdot q_{\tau,\tau_L,\tau_R}(\tau,\tau_L,\tau_R).
\end{equation*}

The distribution $q_{a,b}(a,b)$ here is normal:

\begin{equation*}
    \begin{aligned}
        q_{a,b}(a,b) &\propto \exp\Big(\mathbb{E}\big[\log\big(\pi(a,b,\omega,\lambda,\gamma,\tau,\tau_L,\tau_R|X,y)\big)\big|a,b\big]\Big)\\
        &\propto \exp\Big(\mathbb{E}\Big[
        -\sum_{k=1}^{p_R} \frac{a_k^2}{2\tau^2\tau_R^2\lambda_k^2}-\sum_{j=1}^{p_L} \frac{b_j^2}{2\tau^2\tau_L^2\gamma_j^2}\\
        &\qquad\qquad\qquad +(y-0.5)^\top (X_Ra+X_Lb)-\frac{(X_Ra+X_Lb)^\top \Omega(X_Ra+X_Lb)}{2}\Big|a,b\Big]\Big)\\
        &\propto \exp\Big(
        -\frac{\sum_{k=1}^{p_R} a_k^2\mathbb{E}[\lambda_k^{-2}]\mathbb{E}[\tau^{-2}\tau_{R}^{-2}]+\sum_{j=1}^{p_L} b_j^2\mathbb{E}[\gamma_j^{-2}]\mathbb{E}[\tau^{-2}\tau_{L}^{-2}]}{2}\\
        &\qquad\qquad\qquad +(y-0.5)^\top (X_Ra+X_Lb)-\frac{(X_Ra+X_Lb)^\top \mathbb{E}[\Omega](X_Ra+X_Lb)}{2}\Big|a,b\Big]\Big)\\
        &\propto \exp\Big(
        -\frac{\Big(\begin{pmatrix}
            a\\b
        \end{pmatrix}-\mu\Big)^\top \Sigma^{-1} \Big(\begin{pmatrix}
            a\\b
        \end{pmatrix}-\mu\Big)}{2}\Big)\\
        &\propto \exp\Big(
        -\frac{\big(\beta-\mu\big)^\top \Sigma^{-1} \big(\beta-\mu\big)}{2}\Big]\Big),
    \end{aligned}
\end{equation*}

where:

\begin{equation*}
\begin{gathered}
    \Sigma=(X^\top  \mathbb{E}[\Omega]X+D)^{-1}, \qquad\qquad \mu=\Sigma X^\top \mathbb{E}[\Omega]y, \qquad \qquad X=\begin{pmatrix}
        X_R &X_L
    \end{pmatrix},\\
    D=\begin{pmatrix}
        \mathbb{E}[\lambda_k^{-2}]\mathbb{E}[\tau^{-2}\tau_{R}^{-2}] & \cdots & 0\\
        \vdots & \ddots & \vdots \\
        0& \cdots & \mathbb{E}[\gamma_j^{-2}]\mathbb{E}[\tau^{-2}\tau_{L}^{-2}]
    \end{pmatrix}.
\end{gathered}
\end{equation*}

The diagonal matrix $\mathbb{E}[\Omega]$ has entries $\mathbb{E}[\omega_i]$. These may be computed by acknowledging that, within the VB approximation described above, the $\omega_i$ auxiliary variables remain independent from each other and maintain their Polya Gamma distribution:
\begin{equation*}
    \begin{aligned}
        q_{\omega}(\omega) &\propto \exp\Big(\mathbb{E}\big[\log\big(\pi(a,b,\omega,\lambda,\gamma,\tau,\tau_L,\tau_R|X,y)\big)\big|\omega\big]\Big)\\
        &\propto \exp\Big(\mathbb{E}\Big[-\frac{(X\beta)^\top \Omega(X\beta)}{2} +\sum_{i=1}^n \log(p(\omega_i))\Big|\omega\Big]\Big)\\
         &\propto \exp\Big(-\frac{(X\mu)^\top \Omega(X\mu)+\operatorname{tr}\big(\Omega\mathbb{V}[X\beta]\big)}{2}+\sum_{i=1}^n\log(p(\omega_i))\Big)\\
        &= \prod_{i=1}^n \Big(p(\omega_i)\cdot \exp\bigg(
        -\frac{\big(x_i\mu)^2+\mathbb{V}[x_i\beta]}{2}\omega_i\Bigg)\\
    \end{aligned}
\end{equation*}
The last line thus writes $q_{\omega}$ as an independent factorization of distributions of $\omega_i$, where each $\omega_i$ now follows:
\begin{equation*}
    \omega_i \sim PG\Big(1,\sqrt{\big(x_i\mu)^2+\mathbb{V}[x_i\beta]}\Big),
\end{equation*}
whose expectation is therefore:
\begin{equation*}
    \mathbb{E}[\omega_i]=\frac{\operatorname{tanh}\Big(\frac{\sqrt{\big(x_i\mu)^2+\mathbb{V}[x_i\beta]}}{2}\Big)}{2\sqrt{\big(x_i\mu)^2+\mathbb{V}[x_i\beta]}}.
\end{equation*}
Note that the expectations and variances of the quantities $x_i\beta$ are straightforward, as these follow a multivariate normal distribution.

The remaining distributions of global and local shrinkage parameters are almost identical to their linear counterparts, except that $\sigma^2$ is now no longer part of the posterior distribution:

\begin{equation*}
    \begin{aligned}
        q_{\lambda_k}(\lambda_k) &\propto \exp\Big(\mathbb{E}\big[\log\big(\pi(a,b,\omega,\lambda,\gamma,\tau,\tau_L,\tau_R|X,y)\big)\big|\lambda_k\big]\Big)\\
        &\propto \exp\Big(-\log\big(\lambda_k \cdot (1+\lambda_k^2)\big)-\mathbb{E}\Big[\frac{a_k^2}{2\tau^2\tau_R^2\lambda_k^2}\Big|\lambda_k\Big]\Big)\\
        &=\frac{1}{\lambda_k \cdot (1+\lambda_k^2)}\exp\Big(\frac{\mathbb{E}[a_k^2]\mathbb{E}[\tau^{-2}\tau_{R}^{-2}]}{2\lambda_k^2}\Big),\\
    \\
        q_{\gamma_j}(\gamma_j) &\propto \frac{1}{\gamma_j \cdot (1+\gamma_j^2)}\exp\Big(\frac{\mathbb{E}[b_j^2]\mathbb{E}[\tau^{-2}\tau_{L}^{-2}]}{2\gamma_j^2}\Big),\\
    \\
        q_{\tau,\tau_L,\tau_R}(\tau,\tau_L,\tau_R) &\propto \exp\Big(\mathbb{E}\big[\log\big(\pi(a,b,\omega,\lambda,\gamma,\tau,\tau_L,\tau_R|X,y)\big)\big|\tau,\tau_L,\tau_R\big]\Big)\\
        &\propto \exp\Big(-\log\big(\tau^{p}\tau_L^{p_L}\tau_R^{p_R} \cdot (1+\tau^2)\cdot (1+\tau_L^2)\cdot (1+\tau_R^2)\big)\\
        &\qquad\qquad-\mathbb{E}\Big[\sum_{k=1}^{p_R} \frac{a_k^2}{2\tau^2\tau_R^2\lambda_k^2}+\sum_{j=1}^{p_L} \frac{b_j^2}{2\tau^2\tau_L^2\gamma_j^2}\Big|\tau,\tau_L,\tau_R\Big]\Big)\\
        &= \frac{\exp\Big(- \frac{\sum_{k=1}^{p_R}\mathbb{E}[a_k^2]\mathbb{E}[\lambda_k^{-2}]}{2\tau^2\tau_R^2}-\frac{\sum_{j=1}^{p_L}\mathbb{E}[b_j^2]\mathbb{E}[\gamma_j^{-2}]}{2\tau^2\tau_L^2}\Big)}{\tau^{p}\tau_L^{p_L}\tau_R^{p_R} \cdot (1+\tau^2)\cdot (1+\tau_L^2)\cdot (1+\tau_R^2)}.\\
        \end{aligned}
\end{equation*}
All expectations are thus changed by simply removing the term $\mathbb{E}[\sigma^{-2}]$.

\section{Convergence}
In our implementation of Stochastic Variational Inference, we aggregate the estimates between iterations using Stochastic Gradient Descent with momentum. Given the current estimate $\theta^{(t)}$ and the optimal new update as $\theta^{(opt)}$, it updates the parameters as:
\begin{align*}
    &\theta^{(t+1)}=\theta^{(t)}-h \cdot w^{(t+1)},\\
    &w^{(t+1)} = \kappa \cdot w^{(t)}+(1-\kappa) \cdot (\theta^{(t)}-\theta^{(opt)}),
\end{align*}
for suitable choices of a step size $h$ and decay rate $\kappa$.

\subsection{Step size and decay rate}

We propose the following heuristics for the default choices of these two hyperparameters:
\begin{equation*}
    h=\sqrt{\frac{n_b}{n \log(3n)}}, \qquad \kappa=1-\sqrt{\frac{n_b}{n \log(3n)}},
\end{equation*}
where $n_b$ is the batch size and $n$ is the total sample size.\par 

To motivate this choice, we first note that, in one iteration, the effect of the current batch on the parameters vector $\theta$ propagates multiplicatively. More specifically, the new parameter estimate $\theta^{(t+1)}$ depends on the batch-specific optimal value $\theta^{(opt)}$ as follows:

\begin{align*}
    \theta^{(t+1)}&=\theta^{(t)}-h \cdot w^{(t+1)},\\
    &=\theta^{(t)}-h \cdot \Big(\kappa \cdot w^{(t)}+(1-\kappa) \cdot (\theta^{(t)}-\theta^{(opt)})\Big)\\
    &=(1+h\kappa-h) \theta^{(t)}-h\kappa \cdot w^{(t)}+h(1-\kappa)\theta^{(opt)}.\\
\end{align*}

We now propose to choose $h$ and $\kappa$ so that ${h \cdot (1-\kappa)=\frac{1}{N}}$, where $N$ is the number of iterations needed so that every observation has likely been part of at least one of $N$ batches. Suppose that $n_b$ observations are sampled at random with replacement, from a pool of $n$ observations. If $N$ iterations are completed and therefore $N$ batches are sampled, then the average number of unique observations drawn across the $N$ batches is:

\begin{align*}
    \mathbb{E}[\sum_{i=1}^n\mathbb{I}(x_i \text{ is drawn between the $N$ batches})]&=n \cdot \mathbb{P}((x_i \text{ is drawn between the $N$ batches}))=\\
    &=n \cdot \big(1-\mathbb{P}(i \text{ is \textbf{not} drawn between the $N$ batches})\big)\\
    &=n\Big(1-\big(\frac{n-1}{n}\big)^{n_b\cdot N}\Big)\\
\end{align*}
    Knowing that the number of observations is an integer, we might want this expectation to be arbitrarily close to $n$, for instance at least $n-1/3$. In this case, this would require the number of batches $N$ to be at least:
\begin{equation*}
    N \geq \frac{\log(3n)}{n_b\log(1+1/n)} \approx \frac{n\log(3n)}{n_b},
\end{equation*}
which thus would suggest:
\begin{equation*}
    h \cdot (1-\kappa) = \frac{n_b}{n\log(3n)}.
\end{equation*}
The largest possible step size such that the momentum does not update more slowly than the parameters themselves (i.e. $h \geq 1-\kappa$) is obtained for:
\begin{equation*}
    h = (1-\kappa) = \sqrt{\frac{n_b}{n\log(3n)}}.
\end{equation*}

\subsection{ELBO}
We first write the ELBO for the case of linear regression. For the current approximation $q(\theta)$ of the posterior, we may write the ELBO as follows, up to an additive constant:
\begin{equation}
\label{eq:ELBO}
    \begin{aligned}
    \operatorname{ELBO} &= \mathbb{E}[\log(\pi(\theta|y))]-\mathbb{E}[\log(q(\theta))]\\
    &=\mathbb{E}[\log\big(p(y|\theta)\cdot\pi(\theta)\big)]-\mathbb{E}[\log(q(\theta))]\\
    &=\mathbb{E}[\log\big(p(y|\theta)\big)]+\mathbb{E}[\log\big(\pi(\theta)\big)]-\mathbb{E}[\log(q(\theta))]\\
    &=\mathbb{E}[\log\big(p(y|\theta)\big)+\mathbb{E}[\log\big(\pi(\beta|\lambda,\gamma,\tau,\tau_R,\tau_L,\sigma^2)\pi(\lambda)\pi(\gamma)\pi(\tau)\pi(\tau_L)\pi(\tau_R)\pi(\sigma^2)\big)] -\mathbb{E}[\log(q(\theta))]\\
    &=\mathbb{E}[\log\big(p(y|\theta)\big)]+\sum_{j=1}^{p} \mathbb{E}[\log\big(\pi(\beta_j|\lambda,\gamma,\tau,\tau_R,\tau_L,\sigma^2)\big)]+\sum_{j=1}^{p_L}\mathbb{E}[\log\big(\pi(\gamma_j)\big)]+\sum_{k=1}^{p_R}\mathbb{E}[\log\big(\pi(\lambda_k)\big)]\\
    &\qquad +\mathbb{E}[\log\big(\pi(\tau,\tau_L,\tau_R)\big)]+\mathbb{E}[\log(\pi(\sigma^2))]-\mathbb{E}_{q}[\log(q(\theta))]\\
    &=\mathbb{E}[\log\big(p(y|\theta)\big)]+\sum_{j=1}^{p} \mathbb{E}[\log\big(\pi(\beta_j|\lambda,\gamma,\tau,\tau_R,\tau_L,\sigma^2)\big)]+\sum_{j=1}^{p_L}\mathbb{E}[\log\big(\pi(\gamma_j)\big)]+\sum_{k=1}^{p_R}\mathbb{E}[\log\big(\pi(\lambda_k)\big)]\\
    &\qquad +\mathbb{E}[\log\big(\pi(\tau,\tau_L,\tau_R)\big)]+\mathbb{E}[\log(\pi(\sigma^2))]\\
    &\qquad -\Big(\mathbb{E}[\log(q_{\beta,\sigma^2}(\beta,\sigma^2))]+
    \sum_{j=1}^{p_L}\mathbb{E}[\log\big(q_{\gamma_j}(\gamma_j)\big)]+\sum_{k=1}^{p_R}\mathbb{E}[\log\big(q_{\lambda_k}(\lambda_k)\big)]\\
    &\qquad \qquad +
    \mathbb{E}[\log(q_{\tau,\tau_L,\tau_R}(\tau,\tau_L,\tau_R))]\Big),\\
\end{aligned}
\end{equation}
where $\beta = \begin{pmatrix}
    a\\
    b
\end{pmatrix}$. Notice that the distributions $q_\cdot(\cdot)$ have been defined up to a normalizing ``constant". Since these ``constants" depend on the estimated distributions, they actually change in value if the estimated distribution changes, and thus cannot be ignored. We therefore proceed to compute these normalizing constants:

\begin{align*}
    \int q_{a,b,\sigma^2}(\beta,\sigma^2)dadb d\sigma^2 &= \int \frac{1}{(\sigma^2)^{(n+p)/2+1}}\exp\big(-\frac{\sum_{j=1}^{p_L}\frac{b_j^2}{\gamma_j^2\tau_L^2\tau^2}+\sum_{k=1}^{p_R}\frac{a_k^2}{\lambda_k^2\tau_R^2\tau^2}+||y-X_La-X_Rb||^2}{2\sigma^2}\big)d\sigma^2dadb \\
    & = \Gamma(\frac{n+p}{2}) \cdot 2^{(n+p)/2} \int \frac{1}{\big(\sum_{j=1}^{p_L}\frac{b_j^2}{\gamma_j^2\tau_L^2\tau^2}+\sum_{k=1}^{p_R}\frac{a_k^2}{\lambda_k^2\tau_R^2\tau^2}+||y-X_La-X_Rb||^2)^{(n+p)/2}} dadb \\
    & = \Gamma(\frac{n+p}{2}) \cdot 2^{(n+p)/2} \int \frac{1}{\Big((\begin{pmatrix}
        a \\ b
    \end{pmatrix}-\mu)^\top \Sigma^{-1}(\begin{pmatrix}
        a \\ b
    \end{pmatrix}-\mu)^\top +||y||^2-y^\top X\mu\Big)^{(n+p)/2}} dadb\\
    & = \Gamma(\frac{n+p}{2}) \cdot 2^{(n+p)/2} \int \frac{1}{\Big((\beta-\mu)^\top \Sigma^{-1}(\beta-\mu)^\top +||y||^2-y^\top X\mu\Big)^{(n+p)/2}} d\beta\\
    & = \frac{\Gamma(\frac{n+p}{2}) \cdot 2^{(n+p)/2}}{\big(||y||^2-y^\top X\mu\big)^{(n+p)/2}} \int \frac{1}{\Big(1+(\beta-\mu)^\top \Big((||y||^2-y^\top X\mu)\cdot \Sigma\Big)^{-1}(\beta-\mu)^\top \Big)^{(n+p)/2}} d\beta\\
    & = \frac{\Gamma(\frac{n+p}{2}) \cdot 2^{(n+p)/2}}{\big(||y||^2-y^\top X\mu\big)^{(n+p)/2}} \int \frac{1}{\Big(1+\frac{1}{n}(\beta-\mu)^\top \Big(\frac{||y||^2-y^\top X\mu}{n}\cdot \Sigma\Big)^{-1}(\beta-\mu)^\top \Big)^{(n+p)/2}} d\beta \\
    & = \frac{\Gamma(\frac{n+p}{2}) \cdot 2^{(n+p)/2}}{\big(||y||^2-y^\top X\mu\big)^{(n+p)/2}} \cdot  \frac{\Gamma(\frac{n}{2})(n)^{p/2}\pi^{p/2} \cdot |\frac{||y||^2-y^\top X\mu}{n}\Sigma|^{1/2}}{\Gamma(\frac{n+p}{2})} \\
    & = \frac{2^{(n+p)/2} \cdot \Gamma(\frac{n}{2})\pi^{p/2} \cdot |(||y||^2-y^\top X\mu)\Sigma|^{1/2}}{\big(||y||^2-y^\top X\mu\big)^{(n+p)/2}}\\
    & = \frac{2^{(n+p)/2} \cdot \Gamma(\frac{n}{2})\pi^{p/2} \cdot |\Sigma|^{1/2}}{\big(||y||^2-y^\top X\mu\big)^{n/2}}.
\end{align*}

As proven by \cite{Gino}, the normalizing constant for $q_{\lambda_k}(\lambda_k)$ is:

\begin{equation*}
    \int q_{\lambda_k}(\lambda_k)d\lambda_k = \frac{\exp\Big(\frac{\mathbb{E}[a_k^2\sigma^{-2}]\mathbb{E}[\tau^{-2}\tau_{R}^{-2}]}{2}\Big)E_1\Big(\frac{\mathbb{E}[a_k^2\sigma^{-2}]\mathbb{E}[\tau^{-2}\tau_{R}^{-2}]}{2}\Big)}{2},
\end{equation*}

and analogously for $q_{\gamma_j}(\gamma_j)$. The sampling-based procedure to estimate the normalizing constant for the distribution $q_{\tau,\tau_L,\tau_R}(\tau,\tau_L,\tau_R)$ was discussed in Equation~\ref{eq:NormConstTau}:

\begin{equation*}
    \int q_{\tau,\tau_L,\tau_R}(\tau,\tau_L,\tau_R) d\tau d\tau_Ld\tau_R = -\frac{1}{8}\pi \cdot \frac{\Gamma(\frac{p}{2}+1)}{A^{p/2+1}}\frac{\Gamma(\frac{q}{2})}{B^{q/2}}\mathbb{E}_{y \sim \Gamma(\frac{p}{2}+1,A), z \sim \Gamma(\frac{q}{2},B)}\Big[\frac{\sqrt{yz}(z-y)-\sqrt{z}(z-1)+\sqrt{y}(y-1)}{(z-1)(y-1)(z-y)}\Big],
\end{equation*}
where:
\begin{equation*}
    A := \sum_{k=1}^{p_R}\mathbb{E}[a_k^2\sigma^{-2}]\mathbb{E}[\lambda_k^{-2}],
    \qquad \qquad \qquad B:=\sum_{j=1}^{p_L}\mathbb{E}[b_j^2\sigma^{-2}]\mathbb{E}[\gamma_j^{-2}].
\end{equation*}

Now that we have quantified $\log(q)$, we notice that several terms in Equation~\ref{eq:ELBO} simplify:

\begin{align*}
        \mathbb{E}[\log\big(q_{a,b,\sigma^2}(a,b,\sigma^2)\big)] &= -\frac{n+p+2}{2}\mathbb{E}[\log(\sigma^2)]\\
        &\qquad -
        \sum_{k=1}^{p_R} \mathbb{E}[a_k^2\sigma^{-2}]\mathbb{E}[\lambda_k^{-2}]\mathbb{E}[\tau^{-2}\tau_{R}^{-2}]\\
        &\qquad -\sum_{j=1}^{p_L} \mathbb{E}[b_j^2\sigma^{-2}]\mathbb{E}[\gamma_j^{-2}]\mathbb{E}[\tau^{-2}\tau_{L}^{-2}]\\
        &\qquad-\mathbb{E}\Big[\frac{||y-X_Ra-X_Lb||^2}{2\sigma^2}\Big]\\
        &\qquad - \log\Big(\int q_{a,b,\sigma^2}(a,b,\sigma^2)dadb d\sigma^2\Big)\\
        &=\mathbb{E}[\log\big(\pi(\sigma^2)\big)]\ +\mathbb{E}[\log\big(\pi(\beta|\lambda,\gamma,\tau,\tau_L,\tau_R,\sigma^2)\big)] +\mathbb{E}[\log\big(p(y|\theta)\big)]\\
        &\qquad +\sum_{k=1}^{p_R}\mathbb{E}[\log(\lambda_k)]+\sum_{j=1}^{p_L}\mathbb{E}[\log(\gamma_j)]\\
        &\qquad +p\mathbb{E}[\log(\tau)]+p_L\mathbb{E}[\log(\tau_L)]+p_R\mathbb{E}[\log(\tau_R)]\\
        &\qquad - \log\Big(\int q_{\beta,\sigma^2}(\beta,\sigma^2)d\beta d\sigma^2\Big),
\end{align*}

\begin{align*}
        \mathbb{E}[\log\big(q_{\lambda_k}(\lambda_k) \big)] &= -\mathbb{E}[\log(1+\lambda_k^2)] -\mathbb{E}[\log(\lambda_k)] - \frac{1}{2}\mathbb{E}[a_k^2\sigma^{-2}]\mathbb{E}[\tau^{-2}\tau_{R}^{-2}]\mathbb{E}[\lambda_k^2]\\
        & \qquad - \log\Big(\int q_{\lambda_k}(\lambda_k)d\lambda_k\Big)\\
        &= \mathbb{E}[\log\big(\pi(\lambda_k)\big)]-\mathbb{E}[\log(\lambda_k)] - \frac{1}{2}\mathbb{E}[a_k^2\sigma^{-2}]\mathbb{E}[\tau^{-2}\tau_{R}^{-2}]\mathbb{E}[\lambda_k^2]\\
        & \qquad - \log\Big(\int q_{\lambda_k}(\lambda_k)d\lambda_k\Big),
\end{align*}

\begin{align*}
        \mathbb{E}[\log\big(q_{\gamma_j}(\gamma_j) \big)] &= -\mathbb{E}[\log(1+\gamma_j^2)] -\mathbb{E}[\log(\gamma_j)] - \frac{1}{2}\mathbb{E}[b_j^2\sigma^{-2}]\mathbb{E}[\tau^{-2}\tau_{L}^{-2}]\mathbb{E}[\gamma_j^2]\\
        & \qquad - \log\Big(\int q_{\gamma_j}(\gamma_j)d\gamma_j\Big)\\
        &= \mathbb{E}[\log\big(\pi(\gamma_j)\big)]-\mathbb{E}[\log(\gamma_j)] - \frac{1}{2}\mathbb{E}[b_j^2\sigma^{-2}]\mathbb{E}[\tau^{-2}\tau_{L}^{-2}]\mathbb{E}[\gamma_j^2]\\
        & \qquad - \log\Big(\int q_{\gamma_j}(\gamma_j)d\gamma_j\Big),
\end{align*}

\begin{align*}
        \mathbb{E}[\log\big(q_{\tau,\tau_L,\tau_R}(\tau,\tau_L,\tau_R)\big)] &= -\frac{\sum_{k=1}^{p_R}\mathbb{E}[a_k^2\sigma^{-2}]\mathbb{E}[\lambda_k^{-2}]}{2}\mathbb{E}[\tau^{-2}\tau_R^{-2}]\\
        &\qquad -\frac{\sum_{j=1}^{p_L}\mathbb{E}[b_j^2\sigma^{-2}]\mathbb{E}[\gamma_j^{-2}]}{2}\mathbb{E}[\tau^{-2}\tau_L^{-2}]\\
        &\qquad -p\mathbb{E}[\log(\tau)]-p_L\mathbb{E}[\log(\tau_L)]-p_R\mathbb{E}[\log(\tau_R)]\\
        &\qquad -\mathbb{E}[\log(1+\tau^2)]-p\mathbb{E}[\log(1+\tau_L^2)]-q\mathbb{E}[\log(1+\tau_R^2)]\\
        & \qquad - \log\Big(\int q_{\tau,\tau_L,\tau_R}(\tau,\tau_L,\tau_R)d\tau d\tau_Ld\tau_R\Big)\\
        &= -\frac{\sum_{k=1}^{p_R}\mathbb{E}[a_k^2\sigma^{-2}]\mathbb{E}[\lambda_k^{-2}]}{2}\mathbb{E}[\tau^{-2}\tau_R^{-2}]\\
        &\qquad -\frac{\sum_{j=1}^{p_L}\mathbb{E}[b_j^2\sigma^{-2}]\mathbb{E}[\gamma_j^{-2}]}{2}\mathbb{E}[\tau^{-2}\tau_L^{-2}]\\
        &\qquad -p\mathbb{E}[\log(\tau)]-p_L\mathbb{E}[\log(\tau_L)]-p_R\mathbb{E}[\log(\tau_R)]\\
        &\qquad +\pi(\tau) +\pi(\tau_L) +\pi(\tau_R)\\
        & \qquad - \log\Big(\int q_{\tau,\tau_L,\tau_R}(\tau,\tau_L,\tau_R)d\tau d\tau_Ld\tau_R\Big).
\end{align*}

With these simplifications, the ELBO becomes:

\begin{equation*}
    \begin{aligned}
        \operatorname{ELBO} &= \sum_{k=1}^{p_L}\mathbb{E}[a_k^2\sigma^{-2}]\mathbb{E}[\tau^{-2}\tau_{R}^{-2}]\mathbb{E}[\lambda_k^2]+\sum_{j=1}^{p_L}\mathbb{E}[b_j^2\sigma^{-2}]\mathbb{E}[\tau^{-2}\tau_{L}^{-2}]\mathbb{E}[\gamma_j^2]\\
        &\qquad + \log\Big(\int q_{a,b,\sigma^2}dadbd\sigma^2\Big)+ \sum_{k=1}^{p_R}\log\Big(\int q_{\lambda_k}d\lambda_k\Big)+\sum_{j=1}^{p_L}\log\Big(\int q_{\gamma_j}d\gamma_j\Big)+ \log\Big(\int q_{\tau,\tau_L,\tau_R}d\tau d\tau_Ld\tau_R\Big)+ c\\
         &= \sum_{k=1}^{p_R}\mathbb{E}[a_k^2\sigma^{-2}]\mathbb{E}[\tau^{-2}\tau_{R}^{-2}]\mathbb{E}[\lambda_k^2]+\sum_{j=1}^{p_L}\mathbb{E}[b_j^2\sigma^{-2}]\mathbb{E}[\tau^{-2}\tau_{L}^{-2}]\mathbb{E}[\gamma_j^2]\\
        &\qquad +  \frac{\log|\Sigma|}{2}-\frac{p}{2}\log\big(||y||^2-y^\top X\mu\big)\\
        &\qquad +\sum_{k=1}^{p_R}\Bigg(\frac{\mathbb{E}[a_k^2\sigma^{-2}]\mathbb{E}[\tau^{-2}\tau_{R}^{-2}]}{2}+\log\bigg(E_1\Big(\frac{\mathbb{E}[a_k^2\sigma^{-2}]\mathbb{E}[\tau^{-2}\tau_{R}^{-2}]}{2}\Big)\bigg)\Bigg)\\
        &\qquad +\sum_{j=1}^{p_L}\Bigg(\frac{\mathbb{E}[b_j^2\sigma^{-2}]\mathbb{E}[\tau^{-2}\tau_{L}^{-2}]}{2}+\log\bigg(E_1\Big(\frac{\mathbb{E}[b_j^2\sigma^{-2}]\mathbb{E}[\tau^{-2}\tau_{L}^{-2}]}{2}\Big)\bigg)\Bigg)\\
        &\qquad - \frac{p_R+1}{2}\log\Big(\sum_{k=1}^{p_R}\mathbb{E}[a_k^2\sigma^{-2}]\mathbb{E}[\lambda_k^{-2}]\Big) - \frac{p_L+1}{2}\log\Big(\sum_{j=1}^{p_L}\mathbb{E}[b_j^2\sigma^{-2}]\mathbb{E}[\gamma_j^{-2}]\Big)\\
        &\qquad + \log\bigg(-\mathbb{E}_{y \sim \Gamma(\frac{p_L+1}{2},A), z \sim \Gamma(\frac{p_R+1}{2},B)}\Big[\frac{y-z+\sqrt{y}(z-1)-\sqrt{z}(y-1)}{(z-1)(y-1)(z-y)}\Big] \bigg)+c\\
    \end{aligned}
\end{equation*}

For the case of AFT regression, the ELBO takes the same form as in Equation~\ref{eq:ELBO}, except that $\mathbb{E}[\log\big(p(y|\theta)\big)]$ is now split between the censored, unobserved outcomes $t^{(cen)}_{\mathcal{C}}$ and the uncensored outcomes $y_{\mathcal{C}'}$:
\begin{equation*}
    \begin{aligned}
    \operatorname{ELBO} &= \mathbb{E}[\log(\pi(\theta|y))]-\mathbb{E}[\log(q(\theta))]\\
    &=\mathbb{E}[\log\big(p(y_{\mathcal{C}'}|\beta,\lambda,\gamma,\tau,\tau_R,\tau_L,\sigma^2)\big)]+\mathbb{E}[\log\big(p(t^{(cen)}_{\mathcal{C}}|y,\beta,\lambda,\gamma,\tau,\tau_R,\tau_L,\sigma^2)\big)]+\mathbb{E}[\log\big(\pi(\theta)\big)]\\
    &\qquad -\mathbb{E}[\log(q(\theta))].
\end{aligned}
\end{equation*}

Repeating the same steps as above yields the following estimate for the ELBO of an AFT regression model:

\begin{equation*}
    \begin{aligned}
        \operatorname{ELBO} &= \sum_{k=1}^{p_R}\mathbb{E}[a_k^2\sigma^{-2}]\mathbb{E}[\tau^{-2}\tau_{R}^{-2}]\mathbb{E}[\lambda_k^2]+\sum_{j=1}^{p_L}\mathbb{E}[b_j^2\sigma^{-2}]\mathbb{E}[\tau^{-2}\tau_{L}^{-2}]\mathbb{E}[\gamma_j^2]\\
        &\qquad - \frac{n}{2}\log(\mathbb{E}[\sigma^{-2}]) + \sum_{i \in \mathcal{C}}\log\bigg(1-\Phi\Big(\big(y_i-\mathbb{E}[t^{(cen)}_i]\big)\sqrt{\mathbb{E}[\sigma^{-2}]}\Big)\bigg)\\
        &\qquad +  \frac{\log|\Sigma|}{2}-\frac{p}{2}\log\big(||y||^2-y^\top X\mu+\sum_{i \in \mathcal{C}}\mathbb{V}[\log(t_{i}^{(cen)})]\big)\\
        &\qquad +\sum_{k=1}^{p_R}\Bigg(\frac{\mathbb{E}[a_k^2\sigma^{-2}]\mathbb{E}[\tau^{-2}\tau_{R}^{-2}]}{2}+\log\bigg(E_1\Big(\frac{\mathbb{E}[a_k^2\sigma^{-2}]\mathbb{E}[\tau^{-2}\tau_{R}^{-2}]}{2}\Big)\bigg)\Bigg)\\
        &\qquad +\sum_{j=1}^{p_L}\Bigg(\frac{\mathbb{E}[b_j^2\sigma^{-2}]\mathbb{E}[\tau^{-2}\tau_{L}^{-2}]}{2}+\log\bigg(E_1\Big(\frac{\mathbb{E}[b_j^2\sigma^{-2}]\mathbb{E}[\tau^{-2}\tau_{L}^{-2}]}{2}\Big)\bigg)\Bigg)\\
        &\qquad - \frac{p+2}{2}\log\Big(\sum_{k=1}^{p_R}\mathbb{E}[a_k^2\sigma^{-2}]\mathbb{E}[\lambda_k^{-2}]\Big) - \frac{q}{2}\log\Big(\sum_{j=1}^{p_L}\mathbb{E}[b_j^2\sigma^{-2}]\mathbb{E}[\gamma_j^{-2}]\Big)\\
        &\qquad + \log\bigg(-\mathbb{E}_{y \sim \Gamma(\frac{p}{2}+1,A), z \sim \Gamma(\frac{q}{2},B)}\Big[\frac{\sqrt{yz}(z-y)-\sqrt{z}(z-1)+\sqrt{y}(y-1)}{(z-1)(y-1)(z-y)}\Big]\bigg)+c.\\
    \end{aligned}
\end{equation*}

For the case of logistic regression, the density $q_{\beta,\sigma^2}$ is replaced by the normal density $q_\beta$ and the Polya-Gamma density $q_\omega$. The ELBO therefore becomes:
\begin{equation*}
    \begin{aligned}
    \operatorname{ELBO} &=\mathbb{E}[\log\big(p(y|\theta)\big)]+\sum_{j=1}^{p} \mathbb{E}[\log\big(\pi(\beta_j|\lambda,\gamma,\tau,\tau_R,\tau_L)\big)]+\sum_{j=1}^{p_L}\mathbb{E}[\log\big(\pi(\gamma_j)\big)]+\sum_{k=1}^{p_R}\mathbb{E}[\log\big(\pi(\lambda_k)\big)]\\
    &\qquad +\mathbb{E}[\log\big(\pi(\tau,\tau_L,\tau_R)\big)]\\
    &\qquad -\Big(\mathbb{E}[\log(q_{\beta}(\beta))]+\mathbb{E}[\log(q_{\omega}(\omega))]+
    \sum_{j=1}^{p_L}\mathbb{E}[\log\big(q_{\gamma_j}(\gamma_j)\big)]+\sum_{k=1}^{p_R}\mathbb{E}[\log\big(q_{\lambda_k}(\lambda_k)\big)]\\
    &\qquad \qquad +
    \mathbb{E}[\log(q_{\tau,\tau_L,\tau_R}(\tau,\tau_L,\tau_R))]\Big).\\
\end{aligned}
\end{equation*}
The density of each $\omega_i$ in $q_{\omega}$ remains a Polya-Gamma. However, Polya-Gamma appearing in $q_\omega$ also includes an exponential tilting term that does not appear in the prior $\pi(\omega)$. In other words, according to $q_{\omega}$, each $\omega_i$ follows the distribution $PG(0,C_i)$, where:
\begin{equation*}
    C_i=\sqrt{(x_i\mu)^2+\mathbb{V}[x_i\beta]}.
\end{equation*}
Using the formula provided by \cite{polson2013bayesian}, the new normalizing constant for $q_\omega$ is therefore:
\begin{equation*}
    \int q_{\omega}(\omega)d\omega_1 \cdots d\omega_n = \prod_{i=1}^n\int q_{\omega_i}(\omega_i)d\omega_i = \prod_{i=1}^n \frac{1}{\cosh(C_i/2)}
\end{equation*}
The ELBO for logistic regression is therefore:
\begin{equation*}
    \begin{aligned}
        \operatorname{ELBO} &= \sum_{k=1}^{p_R}\mathbb{E}[a_k^2]\mathbb{E}[\tau^{-2}\tau_{R}^{-2}]\mathbb{E}[\lambda_k^2]+\sum_{j=1}^{p_L}\mathbb{E}[b_j^2]\mathbb{E}[\tau^{-2}\tau_{L}^{-2}]\mathbb{E}[\gamma_j^2]\\
        &\qquad +  \frac{\log|\Sigma|}{2}\\
        &\qquad -\sum_{i=1}^{n} \log\big(\cosh(C_i/2)\big)\\
        &\qquad +\sum_{k=1}^{p_R}\Bigg(\frac{\mathbb{E}[a_k^2]\mathbb{E}[\tau^{-2}\tau_{R}^{-2}]}{2}+\log\bigg(E_1\Big(\frac{\mathbb{E}[a_k^2]\mathbb{E}[\tau^{-2}\tau_{R}^{-2}]}{2}\Big)\bigg)\Bigg)\\
        &\qquad +\sum_{j=1}^{p_L}\Bigg(\frac{\mathbb{E}[b_j^2]\mathbb{E}[\tau^{-2}\tau_{L}^{-2}]}{2}+\log\bigg(E_1\Big(\frac{\mathbb{E}[b_j^2]\mathbb{E}[\tau^{-2}\tau_{L}^{-2}]}{2}\Big)\bigg)\Bigg)\\
        &\qquad - \frac{p+2}{2}\log\Big(\sum_{k=1}^{p_R}\mathbb{E}[a_k^2]\mathbb{E}[\lambda_k^{-2}]\Big) - \frac{q}{2}\log\Big(\sum_{j=1}^{p_L}\mathbb{E}[b_j^2]\mathbb{E}[\gamma_j^{-2}]\Big)\\
        &\qquad + \log\bigg(-\mathbb{E}_{y \sim \Gamma(\frac{p}{2}+1,A), z \sim \Gamma(\frac{q}{2},B)}\Big[\frac{\sqrt{yz}(z-y)-\sqrt{z}(z-1)+\sqrt{y}(y-1)}{(z-1)(y-1)(z-y)}\Big]\bigg)+c.\\
    \end{aligned}
\end{equation*}

\subsection{CPO}
\label{subsec:CPO}
We use the widely used estimator proposed by \cite{gelfand1994bayesian} to estimate the CPO of a single observation, and aggregate it multiplicatively:
\begin{equation*}
    \operatorname{CPO}=\Big(\prod_{i=1}^n\mathbb{E}[\frac{1}{\pi(y_i|\theta)}]\Big)^{-1},
\end{equation*}
where $\theta$ is the collection of all the hyperparameters defining the Bayesian regression model. In the case of linear regression, note that the likelihood $\pi(y|\theta)$ only depends on $\eta=X_Ra+X_Lb$ and $\sigma^2$:
\begin{equation*}
    \mathbb{E}[\frac{1}{\pi(y_i|\theta)}]=\mathbb{E}[\frac{1}{\exp(-\frac{(y_i-\eta_i)^2}{2\sigma^2})/\sqrt{2\pi\sigma^2}}]=\mathbb{E}[\frac{1}{\exp(-\frac{(y_i-\eta_i)^2}{2\sigma^2})/\sqrt{2\pi\sigma^2}}].
\end{equation*}
Using the law of total expectation, we may write:
\begin{equation*}
    \begin{aligned}
        \mathbb{E}[\frac{1}{\pi(y_i|\theta)}]&=\mathbb{E}[\sqrt{2\pi\sigma^2}\exp(\frac{(y_i-\eta_i)^2}{2\sigma^2})]\\
        &=\mathbb{E}_{\sigma^2}\Bigg[\mathbb{E}_{a,b}\bigg[\sqrt{2\pi\sigma^2}\exp(\frac{(y_i-\eta_i)^2}{2\sigma^2})\bigg|\sigma^2\bigg]\Bigg] \\
        &=\mathbb{E}_{\sigma^2}\Bigg[\sqrt{2\pi\sigma^2}\mathbb{E}_{a,b}\bigg[\exp(\frac{(y_i-\eta_i)^2}{2\sigma^2})\bigg|\sigma^2\bigg]\Bigg]. \\
    \end{aligned}
\end{equation*}
Conditionally on $\sigma^2$, $a$ and $b$ follow a multivariate normal distribution, therefore $\eta_i \sim \mathcal{N}(\hat{y}_i,v_i \sigma^2)$ where $v_i$ is:
\begin{equation}
\label{eq:vi}
    v_i=(X(X^\top X+D)^{-1}X^\top )_{i,i}=(XD^{-1}X^\top (XD^{-1}X^\top +I)^{-1})_{i,i}=(I-D^{-1}(XD^{-1}X^\top +I)^{-1})_{i,i}<1.
\end{equation}
This allows us to conclude:
\begin{equation*}
    \begin{aligned}
        \mathbb{E}[\frac{1}{\pi(y_i|\theta)}]&=\mathbb{E}_{\sigma^2}\Bigg[\sqrt{2\pi\sigma^2}\mathbb{E}_{a,b}\bigg[\exp(\frac{(y_i-\eta_i)^2}{2\sigma^2})\bigg|\sigma^2\bigg]\Bigg]\\
        &=\mathbb{E}_{\sigma^2}\Big[\sqrt{2\pi\sigma^2}\exp(\frac{(y_i-\hat{y}_i)^2}{2\sigma^2(1-v_i)})\cdot \frac{1}{\sqrt{1-v_i}}\Big]\\
        &=\frac{\sqrt{2\pi}}{\sqrt{1-v_i}}\mathbb{E}_{\sigma^2}\Big[\sqrt{\sigma^2}\exp(\frac{(y_i-\hat{y}_i)^2}{2\sigma^2(1-v_i)})\Big]\\
        &=\frac{\sqrt{2\pi}}{\sqrt{1-v_i}} \cdot \frac{2\sqrt{\pi}\Gamma(n-1)}{2^{n-1}\Gamma(\frac{n-1}{2})^2} \cdot \frac{\frac{(||y||^2-y^\top (X_Ra+X_Lb))^{n/2}}{2^{n/2}}}
        {\big(\frac{||y||^2-y^\top (X_Ra+X_Lb)}{2} + \frac{(y_i-\hat{y}_i)^2}{2(1-v_i)}\big)^{(n-1)/2}} \\
        &\propto \frac{\mathbb{E}[\sigma^{-2}]^{-n/2}}
        {\big(\mathbb{E}[\sigma^{-2}] + \frac{n \cdot (y_i-\hat{y}_i)^2}{(1-v_i)}\big)^{-(n-1)/2}},
    \end{aligned}
\end{equation*}
which relied on the following equality:

\begin{equation*}
    \begin{aligned}
        \mathbb{E}_{z \sim \mathcal{N}(\mu,\sigma^2)}[\exp(\frac{(z-A)^2}{2B^2})]&=\frac{1}{\sqrt{2\pi\sigma^2}}\int_{-\infty}^{+\infty}\exp(\frac{(z-A)^2}{2B^2}-\frac{(z-\mu)^2}{2\sigma^2})dz\\
        &=\frac{1}{\sqrt{2\pi\sigma^2}}\int_{-\infty}^{+\infty}\exp(\frac{(z^2-2Az+A^2)\sigma^2-(z^2-2\mu z+\mu^2)B^2}{2\sigma^2B^2})dz\\
        &=\frac{1}{\sqrt{2\pi\sigma^2}}\int_{-\infty}^{+\infty}\exp(-\frac{(B^2-\sigma^2)z^2-2(\mu B^2 - A \sigma^2)z+\mu^2 B^2 - A^2 \sigma^2}{2\sigma^2B^2})dz\\
        &=\frac{1}{\sqrt{2\pi\sigma^2}}\int_{-\infty}^{+\infty}\exp(-\frac{z^2-2\frac{\mu B^2 - A \sigma^2}{B^2-\sigma^2}z+\frac{\mu^2 B^2 - A^2 \sigma^2}{B^2-\sigma^2}}{2\frac{\sigma^2B^2}{B^2-\sigma^2}})dz\\
        &=\frac{1}{\sqrt{2\pi\sigma^2}}\int_{-\infty}^{+\infty}\exp(-\frac{\Big(z-\frac{\mu B^2 - A \sigma^2}{B^2-\sigma^2}\Big)^2-\frac{(\mu B^2 - A \sigma^2)^2}{(B^2-\sigma^2)^2}+\frac{\mu^2 B^2 - A^2 \sigma^2}{B^2-\sigma^2}}{2\frac{\sigma^2B^2}{B^2-\sigma^2}})dz\\
        &=\frac{\exp\Big(\frac{\frac{(\mu B^2 - A \sigma^2)^2}{(B^2-\sigma^2)^2}-\frac{\mu^2 B^2 - A^2 \sigma^2}{B^2-\sigma^2}}{2\frac{\sigma^2B^2}{B^2-\sigma^2}}\Big)}{\sqrt{2\pi\sigma^2}}\int_{-\infty}^{+\infty}\exp(-\frac{\Big(z-\frac{\mu B^2 - A \sigma^2}{B^2-\sigma^2}\Big)^2}{2\frac{\sigma^2B^2}{B^2-\sigma^2}})dz\\
        &=\frac{\exp\Big(\frac{\frac{(\mu B^2 - A \sigma^2)^2}{(B^2-\sigma^2)^2}-\frac{\mu^2 B^2 - A^2 \sigma^2}{B^2-\sigma^2}}{2\frac{\sigma^2B^2}{B^2-\sigma^2}}\Big)}{\sqrt{2\pi\sigma^2}}\sqrt{2 \pi \frac{\sigma^2B^2}{B^2-\sigma^2}}\\
        &=\exp\Big(\frac{\frac{(\mu B^2 - A \sigma^2)^2}{(B^2-\sigma^2)^2}-\frac{\mu^2 B^2 - A^2 \sigma^2}{B^2-\sigma^2}}{2\frac{\sigma^2B^2}{B^2-\sigma^2}}\Big)\sqrt{ \frac{B^2}{B^2-\sigma^2}}\\
        &=\exp\Big(\frac{(\mu B^2 - A \sigma^2)^2-(\mu^2 B^2 - A^2 \sigma^2)(B^2-\sigma^2)}{2 \sigma^2 B^2 (B^2-\sigma^2)}\Big)\sqrt{ \frac{B^2}{B^2-\sigma^2}}\\
        &=\exp\Big(\frac{-2\mu A \sigma^2 B^2 + \mu^2 \sigma^2 B^2 + A^2 \sigma^2 B^2}{2 \sigma^2 B^2 (B^2-\sigma^2)}\Big)\sqrt{ \frac{B^2}{B^2-\sigma^2}}\\
        &=\exp\Big(\frac{-2\mu A + \mu^2 + A^2 }{2 (B^2-\sigma^2)}\Big)\sqrt{ \frac{B^2}{B^2-\sigma^2}}\\
        &=\exp\Big(\frac{(\mu-A)^2}{2 (B^2-\sigma^2)}\Big)\sqrt{ \frac{B^2}{B^2-\sigma^2}}.
    \end{aligned}
\end{equation*}

For the case of AFT modeling, the contribution of one observation to the CPO depends on whether the observation is censored or not, but it is easily obtained. It requires computing the same expectations as in linear regression:
\begin{equation*}
    \begin{aligned}
        \mathbb{E}[\frac{1}{\pi(y_i|\theta)}]&=
        \begin{cases}
            \mathbb{E}\big[\mathbb{I}(y_i<t^{(cen)}_i)\big] & \text{if }i \in \mathcal{C}\\
            \mathbb{E}\Big[\frac{\sqrt{2\pi\sigma^2}}{\exp(-\frac{(\log(y_i)-x_i\beta)^2}{2\sigma^2})}\Big] & \text{if }i \in \mathcal{C}'\\
        \end{cases}\\
        &=
        \begin{cases}
            \mathbb{P}\big(y_i<t^{(cen)}_i\big) & \text{if }i \in \mathcal{C}\\
            \mathbb{E}\Big[\frac{\sqrt{2\pi\sigma^2}}{\exp(-\frac{(\log(y_i)-x_i\beta)^2}{2\sigma^2})}\Big] & \text{if }i \in \mathcal{C}'
        \end{cases}\\
        &=
        \begin{cases}
            1-\Phi\Big(\frac{\log(y_i)-\log(\hat{y}_i)}{1/\mathbb{E}[\sigma^{-2}]}\Big) & \text{if }i \in \mathcal{C}\\
            \frac{\mathbb{E}[\sigma^{-2}]^{-n/2}}
        {\big(\mathbb{E}[\sigma^{-2}] + \frac{n \cdot (y_i-\hat{y}_i)^2}{(1-v_i)}\big)^{-(n-1)/2}} & \text{if }i \in \mathcal{C}'.
        \end{cases}
    \end{aligned}
\end{equation*}

For the case of logistic regression, the contribution of one observation to the CPO may be estimated as:
\begin{equation*}
    \begin{aligned}
        \mathbb{E}[\frac{1}{\pi(y_i|\theta)}]&=\mathbb{E}[\frac{1+\exp(\eta_i)}{\exp(y_i \cdot \eta_i)}]\\
        &=\begin{cases}
            \mathbb{E}[1+\exp(-\eta_i)] & \text{if }y_i=1\\
            \mathbb{E}[1+\exp(\eta_i)] & \text{if }y_i=0
        \end{cases}\\
        &=\mathbb{E}[1+\exp\big((1-2\cdot y_i) \cdot \eta_i\big)]\\
        &=1+\mathbb{E}[\exp\big((1-2\cdot y_i) \cdot \eta_i\big)]\\
        &=1+\exp\big((1-2\cdot y_i) \cdot \hat{\eta}_i+(1-2\cdot y_i)^2 \cdot v_i\big)\\
        &=1+\exp\big((1-2\cdot y_i) \cdot \hat{\eta}_i+v_i\big),\\
    \end{aligned}
\end{equation*}
where $a$ and $b$ follow a multivariate normal distribution and therefore $\eta_i \sim \mathcal{N}(\hat{\eta}_i,v_i)$ for $v_i$ as in Equation~\ref{eq:vi}.

\clearpage
\appendix
\thispagestyle{empty}

\end{document}